\pdfoutput=1
\documentclass[a4paper,10pt]{article}
\usepackage[T1]{fontenc}
\usepackage[utf8]{inputenc}
\usepackage[english]{babel}
\usepackage{lmodern}
\usepackage[margin=3cm,includefoot,footskip=24pt]{geometry}
\usepackage{amsmath,amssymb,amsthm}
\usepackage{microtype}
\usepackage{tikz}
\usetikzlibrary{arrows.meta,calc}
\usepackage[font=normalsize,labelfont=bf]{caption}
\usepackage[numbers,sort&compress]{natbib}
\usepackage[hyphens]{url}
\usepackage[hidelinks,bookmarksnumbered=true]{hyperref}
\hypersetup{
  pdftitle={Sparse Hitting Sets and Interval Search for Overlapping Tests},
  pdfauthor={Edward Li}
}
\renewenvironment{abstract}
  {\begin{quote}{\centering\bfseries\abstractname\par}\smallskip\noindent}
  {\end{quote}}

\newenvironment{diagramfigure}{\par\addvspace{6pt}\noindent\begin{minipage}{\linewidth}\captionsetup{type=figure}}{\end{minipage}\par\addvspace{6pt}}
\newcommand{\figcap}[1]{\caption{#1}}
\newtheoremstyle{paper}{6pt}{6pt}{\itshape}{}{\bfseries}{.}{.5em}{}
\theoremstyle{paper}
\newtheorem{thm}{Theorem}
\newtheorem{prop}[thm]{Proposition}
\newtheorem{cor}[thm]{Corollary}
\newtheorem{lem}[thm]{Lemma}

\newcommand{\doi}[1]{\href{https://doi.org/#1}{\nolinkurl{https://doi.org/#1}}}
\definecolor{tealink}{RGB}{18,99,106}
\definecolor{warm}{RGB}{180,72,39}
\definecolor{muted}{RGB}{85,94,105}
\tikzset{arr/.style={-{Stealth[length=4.2pt]},line width=.65pt},
 crossmark/.style={text=warm,inner sep=0pt,font=\bfseries},
 panel/.style={rounded corners=2pt,draw=tealink!70,fill=tealink!6,inner sep=4pt}}

\title{\Large\bfseries Sparse Hitting Sets and Interval Search\\for Overlapping Tests}
\author{Edward Li\\[2pt]
  \normalsize Independent researcher\\
  \normalsize\href{mailto:liedward318@gmail.com}{\texttt{liedward318@gmail.com}}}
\date{}

\begin{document}
\maketitle

\begin{abstract}
Given an ordered list of candidates, we seek one that passes
every test. Within any interval, we can count how many candidates
one test rejects or how many two tests reject in common. We study
a family in which two tests follow a fixed pattern except at one
pair of neighbouring positions. With \(u\) individual and \(p\)
joint queries, we can distinguish at most \((2u+1)2^p\) possible
locations of this pair, and this bound is sharp. We give exact
bounds for randomized search and for search in a fixed number of rounds. For two tests on
\(2k\) candidates, each rejecting at most \(k\) and sharing at
least one rejection, the optimal query complexity with at most
\(p\) joint queries is \(\Theta(\log k+k/2^p)\). For any number
of tests subject to cumulative rejection bounds and required
overlaps, we construct a shortest list guaranteed to contain a
passing candidate whenever such a list exists.
\end{abstract}
\section{A list and a search}\label{intro}
Suppose we wish to find, among eight positive integers, one that is
divisible by neither \(2\) nor \(3\). We have two tests at our disposal.
The first rejects multiples of \(2\), and the second rejects multiples
of \(3\). Imagine now that the integers themselves are hidden from us. We are told
only that four are divisible by \(2\), four are divisible by \(3\), and
at least one is divisible by both. Is this enough to guarantee that
one of the eight integers passes both tests?

Let us draw a table with one column for each integer and one row for
each test. A cross records a rejection, so the integer we seek must
occupy a column with no crosses, which we shall call a \emph{clear column}.
Figure~\ref{open} shows one possible arrangement. The numbers along the
top give the positions of the integers in the list.

\begin{diagramfigure}
\centering
\begin{tikzpicture}[x=.91cm,y=.56cm]
\foreach \x in {1,...,8} \node at (\x,1.15) {\(\x\)};
\node[left,muted] at (.28,1.15) {Position};
\fill[tealink!13] (5.5,-1.5) rectangle (6.5,.5);
\draw[muted] (.5,-1.5) rectangle (8.5,.5) (.5,-.5)--(8.5,-.5);
\foreach \x in {1.5,3.5,5.5,7.5}\draw[muted!60,thin] (\x,-1.5)--(\x,.5);
\foreach \x in {2.5,4.5,6.5}\draw[muted,thick] (\x,-1.5)--(\x,.5);
\foreach \x in {1,3,5,7}\node[crossmark] at (\x,0) {\(\boldsymbol\times\)};
\foreach \x in {2,4,5,8}\node[crossmark] at (\x,-1) {\(\boldsymbol\times\)};
\node[left] at (.28,0) {Divisible by \(2\)};
\node[left] at (.28,-1) {Divisible by \(3\)};
\draw[tealink,thick] (4.55,-1.44) rectangle (5.45,.44);
\draw[arr] (6,-2.35)--(6,-1.6);
\node[below] at (6,-2.36) {clear column};
\end{tikzpicture}
\figcap{\label{open}The fifth integer is divisible by both \(2\) and \(3\).
The sixth is divisible by neither.}
\end{diagramfigure}

There are eight crosses, just enough to put one in each column.
But at least two must share a column, as they do in column \(5\)
of Figure~\ref{open}. The eight crosses can therefore occupy at most
seven columns. Even with the table hidden, we know that at least
one column is clear.

Suppose we had to make a list of positions to inspect, with the
guarantee that our list would contain a clear column. Could we safely
leave out even one position? In Figure~\ref{open} the only clear column
is the sixth. Exchange it with whichever column we propose to leave out.
Everything we were told is still true, yet we have just discarded the
only integer that passes both tests. We must keep all eight positions.

\paragraph{A shorter list.}
Now suppose we are told something about the arrangement of the crosses.
Group the columns into four neighbouring pairs,
\((1,2)\), \((3,4)\), \((5,6)\) and \((7,8)\). In each pair the upper cross is on the left.
The lower cross is on the right except in one pair, where it too is
on the left. We are not told which pair this is.

To see all the possibilities, slide the lower cross in column \(5\)
of Figure~\ref{open} one place to the right. This gives the drawing on
the left below, with one cross in every column. For the moment, then,
no integer is divisible by both \(2\) and \(3\). To restore the required
overlap we may slide \emph{any one} of the four lower crosses one place
to the left.
\begin{center}
\begin{tikzpicture}[x=.63cm,y=.50cm]
\foreach \j in {0,1}{
 \begin{scope}[shift={({10.72*\j},0)}]
 \foreach \x in {1,...,8} \node at (\x,1.14) {\(\x\)};
 \ifnum\j=1\fill[tealink!13] (5.5,-1.5) rectangle (6.5,.5);\fi
 \draw[muted] (.5,-1.5) rectangle (8.5,.5) (.5,-.5)--(8.5,-.5);
 \foreach \x in {1.5,3.5,5.5,7.5}\draw[muted!60,thin] (\x,-1.5)--(\x,.5);
 \foreach \x in {2.5,4.5,6.5}\draw[muted,thick] (\x,-1.5)--(\x,.5);
 \foreach \x in {1,3,5,7}\node[crossmark] at (\x,0) {\(\boldsymbol\times\)};
 \foreach \x in {2,4,8}\node[crossmark] at (\x,-1) {\(\boldsymbol\times\)};
 \node[crossmark] at (6-\j,-1) {\(\boldsymbol\times\)};
 \ifnum\j=0
   \draw[arr,tealink,thick] (6,-1.60) to[out=-90,in=-90] (5,-1.60);
 \else
   \draw[tealink,thick] (4.55,-1.44) rectangle (5.45,.44);
 \fi
 \end{scope}}
 \draw[arr,thick] (8.9,-.5)--(10.82,-.5);
\end{tikzpicture}
\end{center}
Here the cross moves from column \(6\) to column \(5\), restoring
Figure~\ref{open}. Where the cross arrives we have two crosses in
one column, a \emph{double mark}. Where it started we have the only
clear column. Had we moved the cross in column \(2\), \(4\) or \(8\)
instead, that column would have been clear.

We may therefore discard the left member of every pair.
Since each right member could be the only one to pass
both tests, we must retain all four. Thus the positions
\(2,4,6,8\) form a shortest list.

\paragraph{Searching the list.}
Although only four positions remain on our list, we may still ask
questions about all eight columns of the original table. Choose any
run of consecutive columns, which we shall call an \emph{interval}.
An \emph{individual query} asks how many crosses lie in a specified
row of the interval. A \emph{joint query} asks how many columns in
the interval contain a double mark.

Let us follow the search when the hidden table happens to be the one
in Figure~\ref{open}. A joint query on columns \(1\) to \(4\) returns
zero. The double mark must therefore lie in the third or fourth pair,
leaving \(6\) and \(8\) as the only possible clear positions. A joint
query on columns \(5\) and \(6\) returns one. The double mark is on
the left of this pair, so the sixth integer passes both tests.

Had the first query returned one, we would have asked about
columns \(1\) and \(2\) instead. In either case, the first query
result tells us which half to search and the second tells us
which pair to keep. Four positions had to be on our list, yet two questions always
suffice to find the clear one.

\subsection{From a list of positions to a hitting set}
The information given to us before we ask any questions is called
the \emph{promise} of the problem. In the first example it specified
how many integers each test rejected and that the tests rejected at
least one integer in common. In the second it also specified the
arrangement in pairs. This extra information reduced the length of
a shortest list from eight to four.

For a general family of tests, let \(R\) be any table consistent with
the promises and let \(G_R\) be the set of its clear positions.
We call a set \(H\) of positions a \emph{universal list}, or a
\emph{hitting set}, if
\[
                 H\cap G_R\ne\varnothing
                 \quad\text{for every allowed table }R.
\]
The word \emph{hit} means that our list contains at least one member of
each possible set \(G_R\). We choose the list from the promises alone.
Only when we begin the search do we receive answers about the particular
table hidden from us.

We first encountered this problem of finding a common choice in the
compact argument for the Generalized Riemann Hypothesis for Dirichlet
\(L\)-functions~\citep{sernau2026compact}. In that setting the columns
are primes in a given residue class and the rows correspond to Dirichlet
\(L\)-functions. Choosing a prime \(d\) modifies each function by an operation called
a \emph{quadratic twist}. We put a cross in column \(d\) whenever the
twisted function in that row has a zero in a prescribed region. Since
the same prime must work for every function, we need one clear column.

In our staircase proof of the common-prime selection lemma~\citep{one},
we bounded the number of rejected primes by adding the rejection counts
in the individual rows. A prime rejected by two rows is counted twice,
just as column \(5\) is in Figure~\ref{open}. This overcount suggested two
questions. If we know how often two tests reject the same candidates,
how much can we shorten the list and still guarantee a survivor?
Once we have such a list, how many interval counts do we need to
locate one? Both questions make sense for any ordered list, and the
search results below do not assume the Generalized Riemann Hypothesis.

\paragraph{Relation to interval group testing.}
In the paired example, regard each pair as an item and call the one
containing the double mark \emph{positive}. A joint query on consecutive
whole pairs asks whether the group contains the positive item. This is
an instance of \emph{interval group testing}. Cicalese et al.\ studied
the case of at most one positive item in a fixed number of
stages~\citep{interval05}. Later work examined how overlapping
intervals help when several items may be positive~\citep{interval07}.

In our example there is exactly one positive item. The drawing also
suggests a second way of finding it. Imagine sliding a lower cross one
place to the left, as before. The number of lower crosses in a given
interval changes only if the cross moves through one of its ends.
Section~\ref{separation} uses this observation to determine how much
we can learn by combining individual and joint queries.

A related distinction occurs in ordered search. A comparison can
separate two large sets of possible answers, whereas an equality test
singles out one. \citet{dagan} study the expected number of such
questions for a given distribution. Here an individual count can
single out either of two pairs, one at each end of the interval.
We give separate limits on the numbers of individual and joint queries
allowed in the worst case. Section~\ref{arbitrary} examines what can
still be guaranteed when we remove the assumption about pairs.

\section{An explicit search window from sparse rejections}\label{window}
In Figure~\ref{open} we had eight crosses for eight columns. We needed
to know that two crosses shared a column before we could be sure that
some column was clear. Imagine rubbing out one of the eight crosses.
However we rearrange the remaining seven, they can occupy at most
seven columns. We no longer need to know which tests reject the same
integer.

Suppose now that we have \(m\) tests and an ordered sequence of
candidates. We shall call the first \(N\) positions our \emph{search
window}. Within this window suppose test \(i\) rejects at most
\(B_i\) candidates, where each \(B_i\) is a nonnegative integer.
The total number of crosses is then at most
\[
                         B=B_1+\cdots+B_m.
\]
If \(B<N\), choose any \(B+1\) columns in the window. To put even
one cross in each of them would require \(B+1\) crosses. At least
one of them must therefore be clear, so any such choice is a universal list.

If the bounds \(B_i\) for this window are our only promises, we cannot
shorten the list. Given any \(B\) columns, let the first test reject the
first \(B_1\) of them, the second test the next \(B_2\), and so on.
All \(B\) columns are now rejected and every
row respects its bound. The same construction can cover a shorter
list by stopping when we reach its end. Thus the minimum length
under these promises is \(B+1\). Checking each candidate against all \(m\) tests takes at
most \(m(B+1)\) individual evaluations.

\pagebreak
\subsection{Three tests with a square-root bound}
\begin{samepage}
So far we have chosen the window and asked how many positions to
keep. In applications we often have to choose the window itself.
Suppose, for instance, that each of three tests rejects at most
\(\sqrt N\) of the first \(N\) candidates, for every positive
integer \(N\). The window grows faster than the bound on the
number of crosses. When we quadruple the number of columns, the
bound only doubles.\par
\end{samepage}

On the left of Figure~\ref{squareroot}, the straight line gives
the number of columns and the curve gives the upper bound
\(3\sqrt N\) on the total number of crosses. They meet at \(N=9\), and
to the right of this point the line lies above the curve. At
\(N=16\) the gap is four, so at least
four of the sixteen columns must be clear. We can afford to leave
out any three. Thus any thirteen of the first sixteen candidates
will do.

\begin{diagramfigure}
\centering
\begin{tikzpicture}[x=.35cm,y=.22cm]
\fill[tealink!14] (9,9) -- (16,16) -- (16,12)
  plot[domain=16:9,samples=45] (\x,{3*sqrt(\x)}) -- cycle;
\draw[muted,densely dotted] (9,0)--(9,9)--(0,9)
  (0,12)--(16,12) (0,16)--(16,16) (16,0)--(16,12);
\draw[arr] (0,0)--(18.6,0) node[right]{\(N\)};
\draw[arr] (0,0)--(0,18.7);
\foreach \x in {9,16} \node[below] at (\x,-.12) {\(\x\)};
\foreach \y in {9,12,16} \node[left] at (-.12,\y) {\(\y\)};
\draw[tealink,thick] (0,0)--(17.5,17.5) node[above left,inner sep=2pt]{\(N\)};
\draw[warm,thick,dashed] plot[domain=0:4.2,samples=86] ({\x*\x},{3*\x});
\node[warm,above left,inner sep=1pt] at (4.6,6.7) {\(3\sqrt N\)};
\fill (9,9) circle (1.7pt);
\draw[<->,>=Stealth,thin] (16,12)--(16,16) node[right,midway]{\(4\)};
\begin{scope}[shift={(22.5,8.4)},x=.67cm,y=.64cm]
\fill[tealink!13] (6,0) rectangle (7,3);
\foreach \x in {1,...,7} \node at (\x-.5,3.5) {\(\x\)};
\foreach \y in {1,2,3} \node[left] at (-.08,3.5-\y) {\(\y\)};
\draw[muted] (0,0) rectangle (7,3);
\foreach \x in {1,...,6}\draw[muted!75,thin] (\x,0)--(\x,3);
\foreach \y in {1,2}\draw[muted!75,thin] (0,\y)--(7,\y);
\foreach \i in {0,1,2}{
  \node[crossmark] at (\i+.5,2.5-\i) {\(\boldsymbol\times\)};
  \node[crossmark] at (\i+3.5,2.5-\i) {\(\boldsymbol\times\)};}
\draw[arr] (6.5,-.72)--(6.5,-.06);
\node[below left,inner sep=1.5pt] at (6.7,-.72) {seventh position};
\end{scope}
\end{tikzpicture}
\figcap{\label{squareroot}On the left the vertical gap at \(N=16\)
gives the number of columns guaranteed to be clear. On the right
three tests use two crosses apiece to reject the first six candidates.
A third cross in any row would violate the bound at \(N=7\).}
\end{diagramfigure}

We can find a smaller window by counting the crosses row by row.
At \(N=7\) the bound on each row lies between two and three.
Since a row contains a whole number of crosses, it can contain at
most two. The three rows together can therefore reject at most six
of the first seven candidates.

The table on the right shows why we cannot stop at six. The first
three crosses lie in different rows, and no row receives its second
cross before position \(4\), when \(\sqrt N\) first reaches two.
Leaving every later column clear gives an arrangement that respects
the bound at every window length. Thus seven is the smallest window
in which success is guaranteed.

\subsection{Choosing a window for a general power bound}
The reason for trying a square such as sixteen becomes clear if we write
\(N=r^2\).
The upper bound \(3\sqrt N\) becomes \(3r\), and the inequality
\(3r<r^2\) reduces to \(r>3\) for positive \(r\). Thus \(r=4\)
gives the first \emph{square} window for which this calculation works.

The same idea applies whenever the exponent in the rejection bound
is a rational number \(\alpha\) with \(0\le\alpha<1\). Let \(k\)
be its numerator and \(a\) the amount by which its denominator
exceeds \(k\). Then \(\alpha=k/(a+k)\).
For example, with an exponent of \(2/3\) we choose a cube,
so that \((r^3)^{2/3}=r^2\). In general, choosing \(N=r^{a+k}\)
removes the fractional power.

\begin{samepage}
\begin{prop}[Power bound]
Let\label{power} \(a\ge1\), \(k\ge0\) and \(N_0\ge1\) be given integers. Suppose that
for every integer \(N\ge N_0\), test \(i\) rejects at most
\(C_i N^{k/(a+k)}\) of the first \(N\) candidates, where
\(C_1,\ldots,C_m\) are known nonnegative integers. Let
\(C=\sum_{i=1}^m C_i\) and choose a positive integer \(r\) such that
\[
                    r^a>C,\qquad r^{a+k}\ge N_0.
\]
Then any \(Cr^k+1\) of the first \(N=r^{a+k}\) candidates include
at least one that passes every test.
\end{prop}
\end{samepage}
\begin{samepage}
\begin{proof}
The second inequality allows us to use the bound on each row.
At the chosen window length we have
\[
                 N^{k/(a+k)}=(r^{a+k})^{k/(a+k)}=r^k.
\]
Adding the bounds on the \(m\) rows gives at most
\[
                 \sum_{i=1}^m C_i r^k=Cr^k<r^a r^k=N
\]
crosses in the window. We can therefore select \(Cr^k+1\) columns.
Even if every cross lies in a different selected column, at least
one of those columns is clear.
\end{proof}
\end{samepage}

Both inequalities in Proposition~\ref{power} can be checked by
integer arithmetic. Trying \(r=1,2,\ldots\) in turn gives the least
admissible \(r\). Larger values also work. In fact, the fraction of
the window we need to inspect is at most
\[
                  \frac{Cr^k+1}{r^{a+k}}=\frac{C}{r^a}+\frac1N.
\]
For fixed \(C,a,k\) this tends to zero as \(r\) increases. This is
the sense in which the lists are \emph{sparse}.

\paragraph{Starting beyond a prescribed position.}
In Figure~\ref{squareroot} we found that \emph{any} thirteen of the
first sixteen candidates would suffice. If we have already examined
the first three, we can simply take the remaining thirteen. At least
one of them passes every test.

Suppose now that we have examined the first \(b\) candidates. How far
must we extend the window to be sure of finding a passing candidate
beyond them? Imagine making the window long enough that at least half
of it remains when we cover up the first \(b\) columns. If there are
fewer than \(N/2\) crosses in the whole window, they cannot mark every
uncovered column, even if they all fall there.

Under the hypotheses of Proposition~\ref{power}, choose \(r\) so that
\[
              N=r^{a+k}\ge\max\{N_0,2b\},\qquad r^a>2C.
\]
The first inequality ensures that the bounds apply and leaves at
least half the window uncovered. Multiplying the second by \(r^k/2\)
gives \(Cr^k<N/2\). Comparing the number of uncovered columns with
the bound on the number of crosses, we obtain
\[
                      N-b\ge N/2>Cr^k.
\]
We can therefore take our list of \(Cr^k+1\) positions entirely
from \(b+1\) through \(N\). If there were only finitely many passing
candidates, we could choose \(b\) large enough to include them all
among the first \(b\). Our list would then give us one more. Hence
infinitely many candidates pass every test.

Suppose, for example, that our candidates are the primes listed
in increasing order. The first ten candidates take us as far as
\(29\), whereas a search among the primes up to \(10\) gives us
only four candidates, \(2,3,5\) and \(7\).

This distinction matters when each test comes with a bound on the
number of primes it rejects up to a given number \(X\). To use the
counting argument of Proposition~\ref{power}, we must compare the
sum of these bounds with the number of candidate primes in the
interval we wish to search. We shall return to this question in
Section~\ref{application}.

\section{How many positions in a proposed list can be covered?}\label{profile}
Let us put back the cross we rubbed out at the beginning of
Section~\ref{window}. We once again have eight crosses for eight
columns. We say that a position is
\emph{covered} if its column contains at least one cross. In
Figure~\ref{open} the two crosses in column \(5\) cover just one
position between them. The remaining six can bring
the total to at most seven.

To see whether a proposed list \(H\) is universal, let us try to make
it fail. Can we place the crosses so as to cover every position in
\(H\) while keeping all the promises? One such table suffices to
defeat the list. If none exists, the list is universal.

\paragraph{Two lists of the same length.}
Consider two tests on sixteen candidates. Each test may reject at
most two of the first four candidates and at most four of the
sixteen. The tests must also reject at least one of the first four
in common. We shall call columns \(1\) to \(4\) the first
\emph{batch} and columns \(5\) to \(16\) the second.

Compare the list \(1,2,3,4\) with the list \(5,6,7,8\).
In the first four columns we can put at most four crosses. At least
two must share a column, so at most three positions can be covered. The first list is therefore
universal. The drawing below shows what can happen to the second.

\begin{center}
\begin{tikzpicture}[x=.74cm,y=.55cm]
\fill[tealink!13] (3,0) rectangle (4,2);
\fill[warm!8] (4,0) rectangle (8,2);
\draw[muted] (0,0) rectangle (16,2) (0,1)--(16,1);
\foreach \x in {1,...,15} \draw[muted!60,thin] (\x,0)--(\x,2);
\draw[black,thick] (4,-.08)--(4,2.08);
\foreach \x in {1,...,16} \node at (\x-.5,2.58) {\(\x\)};
\foreach \i in {1,2} \node[left] at (-.06,2.5-\i) {Test \(\i\)};
\foreach \x in {1,2,5,6} \node[crossmark] at (\x-.5,1.5) {\(\boldsymbol\times\)};
\foreach \x in {1,3,7,8} \node[crossmark] at (\x-.5,.5) {\(\boldsymbol\times\)};
\draw[tealink,thick] (.05,.06) rectangle (.95,1.94);
\draw[tealink] (0,3.15)--(0,3.47)--(4,3.47)--(4,3.15);
\node[above,inner sep=2pt] at (2,3.47) {At most two per row};
\draw[tealink] (0,-.16)--(0,-.49)--(16,-.49)--(16,-.16);
\node[below,inner sep=2pt] at (8,-.49) {At most four per row in all sixteen columns};
\end{tikzpicture}
\end{center}
Read down the first four columns. Both tests reject the first
candidate, each of the next two fails one test, and the fourth
passes both. Now read across either row. The two crosses in the
first batch count towards the four allowed in the whole row. Each
test can still reject two more candidates. Placing these four
remaining crosses in different columns covers the entire second
list.

\paragraph{Cumulative bounds and shared rejections.}
Let \(m\ge1\) be the number of tests. Divide the \(N\) positions
into \(T\ge1\) consecutive batches \(V_1,\ldots,V_T\)
of sizes \(n_1,\ldots,n_T\), so that \(N=\sum_{t=1}^T n_t\).
Let \(R_{it}\subseteq V_t\) be the set
of positions rejected by test \(i\) in batch \(t\).

Read across row \(i\), adding the numbers of crosses in successive
batches. The running total at the end of batch \(t\) counts the
rejections \emph{through} that batch. Our first promise puts an
upper bound \(B_i(t)\) on this sum.

Now choose a nonempty group of tests \(S\subseteq\{1,\ldots,m\}\)
and read down each column \emph{in} batch \(t\). Count the column
once if every row in \(S\) contains a cross there. This picks out
the positions common to all the sets \(R_{it}\) with \(i\in S\).
Our second promise puts a lower bound \(L_{S,t}\) on the size of
this intersection. Thus
\begin{equation}\label{promises}
 \sum_{u=1}^{t}|R_{iu}|\le B_i(t),\qquad
 \left|\bigcap_{i\in S}R_{it}\right|\ge L_{S,t}.
\end{equation}
In the drawing each row gives \(2+2=4\), while in the first batch
only column \(1\) carries both crosses. The bounds are \(B_i(1)=2\)
and \(B_i(2)=4\) for both tests, and \(L_{\{1,2\},1}=1\).
All bounds are nonnegative integers. An unspecified lower bound
is zero. For a group of one test, the second inequality prescribes
a minimum number of crosses in that row of the batch.

\pagebreak[2]
\begin{samepage}
\paragraph{Exchanging columns within a batch.}
In the drawing the list \(1,2,3\) is covered, whereas \(2,3,4\)
contains a clear position. Exchange columns \(1\) and \(4\).
Now \(2,3,4\) is covered and \(1,2,3\) contains a clear position.
Both arrangements satisfy the same promises.\par\nobreak

Suppose, more generally, that an allowed table covers a list \(H\).
Replace a listed position by an unlisted one in the same batch.
To cover the new list, exchange the two whole columns in the table.
Each row keeps its count. Since the crosses in a column travel
together, each group of tests still rejects the same number of
candidates in common. These are our only promises, so the new
table is allowed.\par\nobreak

The very same exchange takes us back. Thus if either list can be
covered, so can the other. By successive exchanges we can bring the listed
positions to the front of each batch. To decide whether a list can
be covered, we therefore need only know how many of its positions
lie in each batch.\par
\end{samepage}
Let us first determine how many distinct positions the crosses
can cover in a single batch. In doing so we shall discover which
pairs of tests to query when we search the list in Section~\ref{find}.

\subsection{Counting coincidences just once}\label{forest}
With two tests, counting the covered positions was fairly
straightforward. We added the numbers of crosses in the two
rows and subtracted one for each column in which both rows
contained a cross. Would the same procedure work if we had
three tests and made this correction for each of the three pairs?

Let us try it. Suppose that tests \(1\) and \(2\) must reject
at least two candidates in common, and that tests \(2\) and \(3\)
must reject at least one in common. Draw just enough crosses
to meet these requirements, two in each of the first two rows
and one in the third. The two crosses in the first row leave us no choice about where to
put the two in the second. They must go immediately below them.
The third row has a choice, but whichever of the two columns we
choose, its one cross must lie below a cross in the second row.
Thus the five crosses cover just two positions.

Suppose we now require tests \(1\) and \(3\) to reject
at least one candidate in common. At first sight this
appears to impose a further restriction. But consider the
two possible positions for the cross in the third row.
Whichever we choose, it lies beneath a cross in each of
the first two rows. The new requirement is therefore
satisfied automatically. Let us now apply our earlier counting procedure. The first
and second rows coincide twice, the second and third once,
and the first and third once. Starting with five crosses
and subtracting these coincidences gives
\(5-(2+1+1)=1\). Yet we can see in the drawing below
that two positions are covered.

\begin{center}
\begin{tikzpicture}[x=1cm,y=1cm,
  row/.style={draw=tealink,fill=white,circle,minimum size=6mm,inner sep=1pt},
  weight/.style={fill=white,inner sep=1.4pt}]
\node at (0,2.11) {\textbf{Five crosses}};
\fill[tealink!12] (-.62,-.10) rectangle (0,1.58);
\draw[muted] (-.62,-.10) rectangle (.62,1.58)
  (0,-.10)--(0,1.58) (-.62,.46)--(.62,.46)
  (-.62,1.02)--(.62,1.02);
\foreach \y/\i in {1.3/1,.74/2,.18/3}{
  \node[left] at (-.70,\y) {\(\i\)};
  \node[crossmark] at (-.31,\y) {\(\boldsymbol\times\)};}
\foreach \y in {1.3,.74} \node[crossmark] at (.31,\y) {\(\boldsymbol\times\)};
\node at (0,-.60) {Two positions};
\draw[arr,muted] (1.01,.74)--(2.04,.74);
\foreach \x/\j in {4/0,9/1}{
 \begin{scope}[shift={(\x,0)}]
 \draw[thick,tealink] (-1.23,.06)--(0,1.39) node[weight,midway]{\(2\)}
   --(1.23,.06) node[weight,midway]{\(1\)};
 \ifnum\j=0
  \node at (0,2.11) {\textbf{All three pairs}};
  \draw[thick,warm] (-1.23,.06)--(1.23,.06) node[weight,midway]{\(1\)};
  \node at (0,-.60) {\(5-(2+1+1)=1\)};
 \else
  \node at (0,2.11) {\textbf{Two joins}};
  \draw[muted,densely dotted] (-1.23,.06)--(1.23,.06);
  \node at (0,-.60) {\(5-(2+1)=2\)};
 \fi
 \node[row] at (-1.23,.06) {\(1\)};
 \node[row] at (0,1.39) {\(2\)};
 \node[row] at (1.23,.06) {\(3\)};
 \end{scope}}
\draw[arr,muted] (5.88,.74)--(7.12,.74);
\end{tikzpicture}
\end{center}
Each dot in the middle drawing stands for a row. The number on
each line gives the minimum number of positions the two rows
must reject in common.

Read down the shaded column. The first cross covers the position.
The next two cover no new position. Yet the second forms one pair
with the first, and the third forms two pairs, one with each cross
above it. In this column we subtracted three times instead of twice. Now follow the solid lines on the right. Join rows \(1\) and \(2\)
first. Their four crosses occupy \(4-2=2\) columns. Joining row
\(3\) to row \(2\) adds \(1-1=0\) new columns.

Rows \(1\) and \(3\) are now connected through row \(2\).
The dotted line would close the triangle. If we used it too,
we would subtract twice for the single cross in row \(3\).
We omit this line from the count. All three requirements still
apply to the table.

\paragraph{Reading the requirements one level at a time.}
To see why we began with the edge labelled \(2\), imagine drawing
a separate picture for each successive coincidence. At height
\(1\) we draw an edge for every pair required to coincide at least
once. At height \(2\) we keep only those required to coincide at
least twice. In the triangle there is just one such pair.

\begin{diagramfigure}
\centering
\begin{tikzpicture}[x=1cm,y=1cm,
  vertex/.style={draw=tealink,circle,minimum size=5.7mm,inner sep=1pt,fill=white}]
\node at (0,2.09) {\textbf{Height \(1\)}};
\node at (4.45,2.09) {\textbf{Height \(2\)}};
\draw[tealink,thick] (0,1.35)--(1.1,.12);
\draw[densely dotted,muted] (-1.1,.12)--(1.1,.12);
\foreach \x in {0,4.45}{
  \draw[tealink,thick] (\x-1.1,.12)--(\x,1.35);
  \node[vertex] at (\x-1.1,.12) {\(1\)};
  \node[vertex] at (\x,1.35) {\(2\)};}
\node[vertex] at (1.1,.12) {\(3\)};
\node at (0,-.56) {Rows \(1,2,3\)};
\node at (4.05,-.56) {Rows \(1,2\)};
\draw[arr,muted] (1.78,.76)--(2.68,.76);
\draw[arr,muted] (5.39,.76)--(6.65,.76);
\begin{scope}[shift={(8.26,0)}]
\node at (0,2.09) {\textbf{One column per height}};
\fill[tealink!12] (-.64,-.13) rectangle (0,1.46);
\draw[muted] (-.64,-.13) rectangle (.64,1.46) (0,-.13)--(0,1.46)
  (-.64,.4)--(.64,.4) (-.64,.93)--(.64,.93);
\foreach \y/\i in {1.195/1,.665/2,.135/3}{
  \node[left] at (-.71,\y) {\(\i\)};
  \node[crossmark] at (-.32,\y) {\(\boldsymbol\times\)};}
\foreach \y in {1.195,.665} \node[crossmark] at (.32,\y) {\(\boldsymbol\times\)};
\node at (-.32,-.56) {\(1\)};
\node at (.32,-.56) {\(2\)};
\end{scope}
\end{tikzpicture}
\figcap{\label{tree}Each height in this example gives one column.
At height \(1\) the solid edges already connect all three rows.
At height \(2\) rows \(1\) and \(2\) must still meet. Reading the
columns from left to right gives back the five crosses.}
\end{diagramfigure}

The useful feature of this construction is that it tells us
where to put the crosses. At each height put all rows joined
by a path of edges into one \emph{connected component}. A dot
on its own counts as a component too. Give each component its
own column and put a cross there in every row of the component.
This is one way of meeting the requirements. An arbitrary table
need not have its crosses arranged in this fashion.

\paragraph{From pairs to groups.}
Suppose that three tests must reject at least one candidate
in common. In both tables in Figure~\ref{pairgroup} every row
has two crosses and every pair of rows meets once.
Run your eye down each column in turn, looking for three crosses.

\begin{diagramfigure}
\centering
\begin{tikzpicture}[x=1cm,y=1cm]
\foreach \j/\titletext in {0/Three different positions,1/One shared position}{
  \begin{scope}[shift={({6.6*\j},0)}]
  \node at (0,2.55) {\textbf{\titletext}};
  \ifnum\j=1
    \fill[tealink!14] (-1.52,0) rectangle (-.76,1.65);
  \fi
  \foreach \i in {1,2,3,4}
    \node at ({.76*(\i-2.5)},1.96) {\(\i\)};
  \foreach \i in {1,2,3}
    \node[left] at (-1.62,{.55*(3.5-\i)}) {\(\i\)};
  \draw[muted] (-1.52,0) rectangle (1.52,1.65);
  \foreach \x in {-.76,0,.76} \draw[muted] (\x,0)--(\x,1.65);
  \foreach \y in {.55,1.1} \draw[muted] (-1.52,\y)--(1.52,\y);
  \ifnum\j=0
    \def\marks{1/1,1/2,2/2,2/3,3/1,3/3}
  \else
    \def\marks{1/1,1/2,2/1,2/3,3/1,3/4}
  \fi
  \foreach \r/\c in \marks
    \node[crossmark] at ({.76*(\c-2.5)},{.55*(3.5-\r)}) {\(\boldsymbol\times\)};
  \end{scope}}
\end{tikzpicture}
\figcap{\label{pairgroup}On the left, rows \(1\) and \(2\) meet in
column \(2\), rows \(2\) and \(3\) in column \(3\), and rows \(1\)
and \(3\) in column \(1\). On the right all three pairs meet in
column \(1\).}
\end{diagramfigure}

The row totals and the three pairwise counts agree, yet only
the second table meets our requirement. We shall use this
distinction in two ways. To bound the number of positions
covered, we can use the fact that each pair must meet. To
attain the bound, we must arrange for the whole group to meet
in the same column.

Let us first determine how many crosses we are obliged to
place in each row. Consider, for instance, a test belonging
to two groups, one requiring two common rejections and the
other requiring three. Must we provide five crosses for
this test? The same rejection may serve both groups, so
three crosses may suffice. Fewer than three, however, could
never meet the second requirement.

More generally, consider a single batch of \(n\) columns.
Since we shall be working within this batch, we omit the
index \(t\). Let \(R_i\) be the set of positions rejected
by test \(i\), and let \(L_S\) denote the minimum number
of positions that the tests in \(S\) must reject in common. Every group containing test \(i\) imposes a lower bound
on the number of crosses in its row. The largest of these
bounds gives the number \(d_i\) of compulsory crosses.
Writing \(y_i\) for the number of additional crosses, we
have
\[
d_i=\max_{S\ni i}L_S,\qquad |R_i|=d_i+y_i.
\]
If no group containing \(i\) requires a cross, then \(d_i=0\).

We now know how many crosses each row needs. Where should
we put them so that one cross can serve two groups?

Let us first reproduce the shaded column in
Figure~\ref{pairgroup}. Draw a dot for each row and join
row \(3\) to rows \(1\) and \(2\). All three dots now belong
to one connected component, so we give them a single column.
Joining rows \(1\) and \(2\) directly would make no difference.
We can bring together any number of rows in this way by
choosing one as the centre and joining it to each of the
others. The resulting drawing is called a \emph{star}. Suppose the same three rows must meet in three distinct
columns. We draw their star at heights \(1\), \(2\) and \(3\),
giving it a fresh column each time. We can record all three
appearances in a single drawing by giving each edge weight \(3\).

To see how the two requirements in our example fit together,
suppose row \(3\) must also meet a fourth row twice. Draw the
edge from row \(3\) to row \(4\) at heights \(1\) and \(2\).
At both heights the new edge joins the star at the dot for
row \(3\), so the cross in that row serves both groups.
At height \(3\) only the original star remains. Thus row \(3\)
needs just three crosses.

In general, for each group \(S\) with \(L_S>0\), give every
edge of its star weight \(L_S\). At height \(h\) draw one dot
for each row with \(d_i\ge h\) and keep the edges of weight
at least \(h\). The members of \(S\) are then connected at
each of the first \(L_S\) heights, whichever member we chose
as centre. A group of one requires only a dot at these heights.
If two stars give the same edge with the same weight, we draw
it once.

We can now count the columns directly from the drawing.
Each connected component, even an isolated dot, receives a
fresh column. Let \(c_h\) count the components at height \(h\).
Since no row needs more than \(D=\max_i d_i\) compulsory
crosses, no dots appear above height \(D\). The total number
of columns is therefore
\[
                    p=\sum_{h=1}^{D}c_h.
\]
In Figure~\ref{tree} we had one component at each of two heights,
so \(p=1+1=2\). If \(D=0\), the sum is empty and \(p=0\). We shall show that no arrangement of the compulsory crosses
can cover more than \(p\) positions, and that each extra cross
can increase this bound by at most one. If the batch has fewer
than \(p\) positions, we shall see how to fit the construction
into the available space.

\begin{lem}[Maximum coverage within a batch]\label{local}
	Consider \(m\) tests on a batch of \(n\) positions.
	For each nonempty group \(S\) of tests, require its
	members to reject at least \(L_S\) positions in common.
	Let
	\[
	d_i=\max_{S\ni i}L_S,\qquad D=\max_i d_i,
	\]
	and let \(p\) be the total number of connected components
	over all heights in the construction above. If these requirements are satisfied and test \(i\)
	rejects \(d_i+y_i\) positions, with \(y_i\ge0\), then
	at most \(p+\sum_i y_i\) distinct positions are rejected
	by at least one test. Moreover, if \(D\le n\), any prescribed set of
	\(\min(n,p)\) positions can be covered exactly while
	satisfying all the requirements and using only \(d_i\)
	crosses in each row \(i\).
\end{lem}

\begin{proof}
\emph{An upper bound for every arrangement.}
In the triangle at the beginning of this subsection we
subtracted twice for a single cross. To avoid doing so again,
we shall keep track of the rows we have already joined.

Start with each row in a component of its own. Consider the
edges in decreasing order of weight, breaking ties arbitrarily.
Keep an edge if it joins two different components. Otherwise
pass over it. The edges we keep form a \emph{forest} \(F\),
since the last edge of a cycle would join two dots already
connected by a path. At each stage let a component stand for the set of columns covered
by its rows. Suppose an edge of weight \(w\) joins components
covering sets \(A\) and \(B\). The two rows at its ends must reject
at least \(w\) positions in common, all of which belong to
\(A\cap B\). Thus
\[
     |A\cup B|=|A|+|B|-|A\cap B|\le |A|+|B|-w.
\]
Before the first join, the sum of the sizes of these sets is \(\sum_i(d_i+y_i)\).
Each join reduces it by at least the weight of the edge used.
At the end every covered position is counted at least once, even
if it occurs in several of the remaining components. Hence
\[
        \left|\bigcup_i R_i\right|
        \le \sum_i(d_i+y_i)-\sum_{e\in F}w_e,
\]
where \(w_e\) is the weight of edge \(e\).

\emph{Why the order matters.}
The inequality holds in any order, provided we join only
separate components. How much we can subtract, however,
depends on the order. In Figure~\ref{joinlayers} each of four rows has two crosses.
Rows \(1\) and \(2\) must meet at least twice, as must rows
\(3\) and \(4\). In addition, rows \(1,2,3\) must all meet
at least once. Taking row \(3\) as the centre of this group
gives the two edges of weight \(1\).

\begin{diagramfigure}
\centering
\begin{tikzpicture}[x=1cm,y=1cm,
  vert/.style={circle,draw=tealink,minimum size=5.8mm,inner sep=1pt,fill=white},
  skipped/.style={densely dotted,muted,thick}]
\foreach \j in {0,1}{
  \begin{scope}[shift={(0,{-3.26*\j})}]
  \foreach \i in {1,2,3,4} \node[vert] (v\j\i) at ({1.4*(\i-1)},.74) {\(\i\)};
  \ifnum\j=0
    \tikzset{edgeA/.style={skipped},edgeB/.style={warm,thick}}
    \def\stacks{1/1/3/warm,1/2/3/warm,2/3/4/tealink}
    \node at (2.1,2.39) {\textbf{Lighter edges first}};
    \node at (12.27,2.39) {\textbf{Upper bound}};
    \node at (7.95,2.39) {\textbf{One stack per join}};
    \node at (12.27,.93) {\(8-(1+1+2)=4\)};
  \else
    \tikzset{edgeA/.style={tealink,thick},edgeB/.style={skipped}}
    \def\stacks{2/1/2/tealink,2/3/4/tealink,1/2/3/warm}
    \node at (2.1,2.39) {\textbf{Heavier edges first}};
    \node at (12.27,.93) {\(8-(2+2+1)=3\)};
  \fi
  \draw[edgeA] (v\j1)--(v\j2) node[midway,below]{\(2\)};
  \draw[edgeB] (v\j1) to[out=65,in=115]
    node[midway,above,inner sep=1pt]{\(1\)} (v\j3);
  \draw[thick,warm] (v\j2)--(v\j3) node[midway,below]{\(1\)};
  \draw[thick,tealink] (v\j3)--(v\j4) node[midway,below]{\(2\)};
  \draw[arr,muted] (4.67,.93)--(5.39,.93);
  \foreach \w/\i/\k/\ink [count=\col from 0] in \stacks{
    \foreach \h in {1,...,\w}
      \draw[draw=\ink,fill=\ink!13] ({6.6+.90*\col},{.03+.90*(\h-1)}) rectangle ++(.90,.90);
    \node at ({7.05+.90*\col},-.26) {\(\i,\k\)};}
  \foreach \y/\h in {.48/1,1.38/2} \node[left] at (6.51,\y) {\(h=\h\)};
  \draw[arr,muted] (9.62,.93)--(10.45,.93);
  \end{scope}}
\end{tikzpicture}
\figcap{\label{joinlayers}The dotted edge is the one we pass over.
Each stack is labelled by the pair of rows joined.
In the lower drawing one more square survives at height \(2\).}
\end{diagramfigure}

In the upper drawing the two lighter edges already connect
rows \(1\) and \(2\) through row \(3\). We must pass over the
heavier edge between them. Joining rows \(3\) and \(4\) brings
the total weight to four. In the lower drawing we keep both
heavier edges. Either lighter edge then joins the two pairs,
bringing the total weight to five.

\emph{Counting the joins by height.}
Each retained edge \(e\) gives a stack of \(w_e\) unit squares.
Read across the stacks at height \(2\). In the upper drawing
the path through row \(3\) has disappeared. Only rows \(3\)
and \(4\) remain joined. In the lower drawing both pairs are
still joined. Here the five squares give \(2+2+1\) by stacks
and \(3+2\) by layers. In general, take the heavier edges first and stop after all
edges of weight at least \(h\). Each edge we passed over had
its ends joined by a path of edges already kept. Each of these
has weight at least \(h\), so the entire path survives at
height \(h\). On the dots present at this height the retained
edges therefore give the same components as the full drawing.

Let \(v_h\) be the number of dots at height \(h\). We begin with
\(v_h\) separate dots and end with \(c_h\) components. Each join
reduces the number of components by one, so the layer at
height \(h\) contains \(v_h-c_h\) squares. Adding the \(v_h\) counts one dot for row \(i\) at each of its
\(d_i\) heights. Adding the \(c_h\) gives \(p\). Counting the same
squares down the stacks and then across the layers gives
\begin{equation}\label{charge}
  \sum_{e\in F}w_e
     =\sum_{h=1}^{D}(v_h-c_h)
     =\sum_i d_i-p.
\end{equation}
The upper bound on coverage is therefore
\(\sum_i(d_i+y_i)-(\sum_i d_i-p)=p+\sum_i y_i\).

\begin{samepage}
\emph{Attaining the bound with the compulsory crosses.}
We have shown that the compulsory crosses can cover at most
\(p\) positions. Suppose that \(D\le n\). We must show that
we can cover exactly the positions in any prescribed set of
size \(\min(n,p)\) using just these crosses.

Let us begin by allowing ourselves as many columns as we wish.
Give each component at each height a separate column and put
a cross there in every row of the component. This gives us
\(p\) occupied columns. Row \(i\) receives one cross at each
of its \(d_i\) heights. At each of the first \(L_S\) heights,
the star for \(S\) puts all its members in the same component.
They therefore receive crosses in the \emph{same} column.
Since different heights give distinct columns, all the members
of \(S\) meet in at least \(L_S\) positions.\par
\end{samepage}

If \(p\le n\), we can simply assign these \(p\) columns to the
prescribed positions. If \(p>n\), we must fit the same crosses
into fewer columns.

Consider the lower drawing in Figure~\ref{joinlayers}. The
eight compulsory crosses can cover at most \(8-5=3\) positions.
The table on the left of Figure~\ref{joinmerge} attains this
bound. The single component at height \(1\) gives us column
\(1\), and the two components at height \(2\) give us columns
\(2\) and \(3\). Suppose we have room for only two columns.

\begin{diagramfigure}
\centering
\begin{tikzpicture}[x=1cm,y=1cm]
\foreach \j/\x/\n/\heading in
  {0/0/3/Before merging,1/4.9/2/Merge \(1\) and \(2\),2/9.5/2/Merge \(2\) and \(3\)}{
  \begin{scope}[shift={(\x,0)}]
  \node at ({.56*\n},3.22) {\textbf{\heading}};
  \ifnum\j=1
    \fill[warm!10] (0,1.1) rectangle (1.12,2.2);
  \else
    \fill[tealink!12] (1.12,0) rectangle ({1.12*\n},2.2);
  \fi
  \foreach \r in {1,2,3,4}{
    \node[left] at (-.08,{.55*(4.5-\r)}) {\(\r\)};
    \node[crossmark] at (.56,{.55*(4.5-\r)}) {\(\boldsymbol\times\)};
    \ifnum\r<3
      \ifnum\j=1
        \draw[warm,thin] (.56,{.55*(4.5-\r)}) circle (.194);
      \else
        \node[crossmark] at (1.68,{.55*(4.5-\r)}) {\(\boldsymbol\times\)};
      \fi
    \else
      \node[crossmark] at ({1.12*\n-.56},{.55*(4.5-\r)}) {\(\boldsymbol\times\)};
    \fi}
  \foreach \k in {0,...,\n} \draw[muted] ({1.12*\k},0)--({1.12*\k},2.2);
  \foreach \y in {0,.55,1.10,1.65,2.2} \draw[muted] (0,\y)--({1.12*\n},\y);
  \ifcase\j
    \foreach \k in {1,2,3} \node at ({1.12*\k-.56},2.55) {\(\k\)};
    \node[left] at (-.08,-.42) {Height};
    \foreach \xpos/\h in {.56/1,1.68/2,2.80/2}
      \node at (\xpos,-.42) {\(\h\)};
  \or
    \node at (.56,2.55) {\(\{1,2\}\)};
    \node at (1.68,2.55) {\(3\)};
    \node at (1.12,-.42) {Rows \(1\) and \(2\) meet once};
  \or
    \node at (.56,2.55) {\(1\)};
    \node at (1.68,2.55) {\(\{2,3\}\)};
    \node at (1.12,-.42) {Rows \(1\) and \(2\) meet twice};
  \fi
  \end{scope}}
\end{tikzpicture}
\figcap{\label{joinmerge}The braces identify the two original columns
being merged. In the middle table each circle marks a collision
of two crosses. On the right all eight crosses survive.}
\end{diagramfigure}

Try merging columns \(1\) and \(2\). In each of the first
two rows the two crosses fall on top of one another. These
rows now meet only once, although they must meet twice. Return to the original table and look at the shaded columns,
\(2\) and \(3\). They belong to the same height. Wherever one
contains a cross, the other has an empty square. We can slide
the crosses in column \(3\) one place to the left without
losing a single one.

As long as more than \(n\) columns remain, we can find two
at the same height. Indeed, if each of the \(D\) heights had
at most one column, there would be at most \(D\le n\) columns
in all. This is the pigeonhole principle. Merge two such columns and give the resulting column their
common height. To see why we can repeat the move, follow a
single row across the table. At any given height it has at
most one cross. A cross in one of the two columns therefore
meets an empty square in the other. The row loses no cross
and still has at most one at that height.

Crosses that shared a column stay together, and columns at
different heights remain distinct. Each group \(S\) thus
continues to meet in at least \(L_S\) distinct columns, one
at each of the first \(L_S\) heights. Each merge reduces the number of columns by one. After
\(p-n\) merges we have exactly \(n\) occupied columns, with
\(d_i\) crosses in each row \(i\). Assigning these columns to
the prescribed positions completes the proof.
\end{proof}

The upper bound is the counting form of Hunter's spanning-tree
inequality~\citep{hunter}. For bounds on the probability of a union
from pairwise intersections, see also \citet{boros}.

\subsection{What must be saved for later batches}\label{reserve}
Suppose that we have placed all the compulsory crosses in
the first batch and that one of the columns on our list is
still clear. A single additional cross would cover it. Consider a row in which we still have room for several
crosses. It is tempting to put one of them in this column.
But every cross we add now will count towards the running
total for that row in every subsequent batch. How many
can we afford to add without leaving too little room for
the compulsory crosses still to come?

Follow one row through three batches of four candidates each.
Suppose one cross is
compulsory in the first batch, three in the second and two in
the third. The running total may reach \(4\) by the end of the
first batch, \(5\) by the end of the second and \(9\) by the
end of the third. At first there appears to be room for three
extra crosses.
Try adding just two. We finish the first batch with three crosses,
well within the allowance of four. The next batch, however,
requires three more, bringing our total to six when only five
are allowed.

\begin{diagramfigure}
\centering
\begin{tikzpicture}[x=1cm,y=.43cm]
\foreach \l/\r/\d/\b/\t in {0/2.1/1/4/1,2.1/4.2/4/5/2,4.2/6.3/6/9/3}{
  \fill[tealink!11] (\l,\d) rectangle (\r,\b);
  \node[below] at ({(\l+\r)/2},0) {\(\t\)};}
\foreach \y in {1,...,9}{
  \draw[muted!28,thin] (0,\y)--(6.3,\y);
  \node[left,inner sep=3pt] at (0,\y) {\(\y\)};}
\draw[muted] (0,9.5)--(0,0)--(6.45,0);
\draw[tealink,very thick] (0,4)-|(2.1,5)-|(4.2,9)--(6.3,9);
\draw[black,thick] (0,1)-|(2.1,4)-|(4.2,6)--(6.3,6);
\draw[warm,thick,dashed] (0,3)-|(2.1,6)-|(4.2,8)--(6.3,8);

\node at (3.15,-1.55) {Batch};
\node[rotate=90] at (-.95,4.6) {Total crosses in the row};
\draw[tealink,very thick] (7.2,8)--(8.15,8) node[right=4pt,black] {Allowance};
\draw[warm,thick,dashed] (7.2,6)--(8.15,6) node[right=4pt,black] {With two extra crosses};
\draw[black,thick] (7.2,4)--(8.15,4) node[right=4pt] {Compulsory crosses};
\fill[tealink!11] (7.2,1.6) rectangle (8.15,2.4);
\node[right] at (8.31,2) {Gap at each step};
\end{tikzpicture}
\figcap{\label{reservefig}Adding two crosses in the first batch
raises every step of the lower staircase by two. The dashed line
fits under the allowance in batches \(1\) and \(3\) but rises
above it in batch \(2\).}
\end{diagramfigure}

Read the gap between the two solid staircases in
Figure~\ref{reservefig} from left to right. Its successive
heights are \(3,1,3\). The narrowest gap limits us to one
extra cross through the first batch. If we use it there, we
cannot add another in the second. By the end of the third
batch we may have used three extras in all.

For the general rule, let \(d_{it}\) be the compulsory number
of crosses in row \(i\) of batch \(t\), and let
\(D_i(t)=\sum_{u=1}^t d_{iu}\) be the running total of these
crosses. We assume throughout that
\[
 d_{it}\le n_t,\qquad D_i(t)\le B_i(t)
 \qquad(1\le i\le m,\ 1\le t\le T).
\]
Both conditions are necessary for a legal table. They also
suffice, since Lemma~\ref{local} lets us meet all the group
requirements in each batch using only the compulsory crosses. Every extra cross used through batch \(t\) still counts at
the end of batch \(v\) for every \(v\ge t\). In row \(i\) it
must fit into every one of the gaps \(B_i(v)-D_i(v)\).
The smallest of these gaps gives the cumulative allowance
\(e_i(t)\) for extra crosses in that row. Adding the allowances
for all rows gives
\begin{equation}\label{spare}
 e_i(t)=\min_{t\le v\le T}\bigl(B_i(v)-D_i(v)\bigr),
 \qquad E(t)=\sum_{i=1}^m e_i(t).
\end{equation}
In our example the three cumulative allowances are \(1,1,3\).
In general, \(e_i(t)\) cannot decrease as we move to the next batch, since
we drop the first gap from the minimum.

Now consider a proposed list \(H\). Write \(h_t=|H\cap V_t|\)
for the number of listed positions in batch \(t\), and \(p_t\)
for the total number of components over all heights in that
batch, as in Section~\ref{forest}. By Lemma~\ref{local} the
compulsory crosses can cover any \(\min(n_t,p_t)\) positions.
If we give the list priority, the number of listed positions
still to cover is therefore
\[
 x_t=(h_t-p_t)_+,\qquad\text{where }z_+=\max\{z,0\}.
\]
Each of these positions needs an extra cross. For each
\emph{prefix}, consisting of batches \(1\) through \(j\), we
compare the number of extra crosses needed with the number
allowed.

\begin{thm}[Certificate for a universal list]
Under\label{certificate} the promises~\eqref{promises}, suppose a legal table exists.
A list \(H\) is universal, meaning that every legal table leaves
at least one listed position clear, if and only if
\begin{equation}\label{criterion}
 \sum_{t=1}^j x_t>E(j)\qquad\text{for some }1\le j\le T.
\end{equation}
\end{thm}
\begin{proof}
\emph{Why an excess forces a clear column.}
Suppose that a legal table covers every position on our list.
We shall show that, through the end of any batch \(j\), the
number of extra crosses needed cannot exceed the number allowed.

Let \(y_{it}\) be the number of extra crosses in row \(i\) of
batch \(t\). All \(h_t\) listed positions in this batch are
covered. By Lemma~\ref{local},
\[
 h_t\le p_t+\sum_i y_{it},
 \qquad\text{so}\qquad
 x_t=(h_t-p_t)_+\le\sum_i y_{it}.
\]
Now follow a single row \(i\) through batch \(j\). Every extra
cross we have counted in that row will still be there at the
end of any later batch \(v\). By then \(D_i(v)\) of the
\(B_i(v)\) crosses allowed are compulsory. Hence, for
\(j\le v\le T\),
\[
 \sum_{t=1}^j y_{it}\le\sum_{t=1}^v y_{it}
 \le B_i(v)-D_i(v).
\]
The left side is independent of \(v\), so it cannot exceed the
smallest of the gaps on the right, namely \(e_i(j)\).
Counting the same extra crosses first by batches and then
by rows gives
\[
 \sum_{t=1}^j x_t
 \le \sum_{t=1}^j\sum_i y_{it}
 =\sum_i\sum_{t=1}^j y_{it}
 \le \sum_i e_i(j)=E(j).
\]
Thus an excess at even one prefix, as in~\eqref{criterion},
forces every legal table to leave a listed column clear.

\emph{How to cover the list when there is no excess.}
Suppose that \(\sum_{u=1}^t x_u\le E(t)\) for every \(t\).
We construct a legal table covering \(H\). In each batch use
Lemma~\ref{local} to cover \(\min(n_t,p_t)\) positions with the
compulsory crosses. Choose listed positions first, filling
any remaining places with unlisted positions. This leaves
exactly \(x_t\) listed columns clear in batch \(t\).

Work through the batches in order, keeping a running count
of the extra crosses in each row. For each listed column
still clear in batch \(t\), put one cross in any row \(i\)
whose count is below \(e_i(t)\). Carry these counts forward
to the next batch. The crosses already placed still fit,
since no row's cumulative allowance decreases.

To see why we can always take the next step, suppose that
every row has exhausted its allowance while a listed column
in batch \(t\) is still clear. We have then placed
\(\sum_i e_i(t)=E(t)\) extra crosses. Each has covered a
different one of the columns left clear by the compulsory
crosses in batches \(1\) through \(t\). Counting the column
still to be covered gives
\[
 \sum_{u=1}^t x_u\ge E(t)+1,
\]
contrary to our assumption. Thus at least one row has room
for another cross. Since the whole column is clear, its
square in any such row is empty.

At the end of each batch \(t\), row \(i\) has used at most
\(D_i(t)+e_i(t)\le B_i(t)\) crosses in all. Adding crosses
preserves every required overlap. The resulting table is legal
and covers the whole list, so \(H\) is not universal.
\end{proof}

\begin{samepage}
\paragraph{Covering a list with no crosses to spare.}
The inequality in Theorem~\ref{certificate} is strict. What
happens if the number of extra crosses needed is \emph{equal}
to the number allowed at the end of every batch?\par\nopagebreak
Return to the three batches of Figure~\ref{reservefig} and
take all twelve positions for our list. Keep the first row
as before, with one compulsory cross in the first batch,
three in the second and two in the third. Add a second row
with no compulsory crosses. In this row we may use two
crosses by the end of the first batch and three in all by
the end of the second. The limit stays at three in the
third batch. There are no further requirements.\par\nopagebreak

\begin{diagramfigure}
\centering
\begin{tikzpicture}[x=1cm,y=1cm]
\tikzset{newmark/.style={circle,draw=warm,fill=warm!8,inner sep=0pt,
  minimum size=14pt,text=warm},slot/.style={draw=muted!65,rounded corners=1.5pt,
  inner sep=0pt,minimum width=.66cm,minimum height=.53cm}}
\foreach \b/\shift in {1/0,2/4.1,3/8.2}{
  \begin{scope}[shift={(\shift,0)}]
  \node at (1.52,2.32) {\textbf{Batch \b}};
  \foreach \c in {0,1,2,3}{
    \pgfmathtruncatemacro{\pos}{4*(\b-1)+\c+1}
    \node at ({.76*(\c+.5)},1.75) {\(\pos\)};}
  \draw[muted] (0,0) rectangle (3.04,1.38) (0,.69)--(3.04,.69);
  \foreach \x in {.76,1.52,2.28}\draw[muted] (\x,0)--(\x,1.38);
  \end{scope}}
\foreach \y/\i in {1.035/1,.345/2}
  \node[left] at (-.1,\y) {Row \(\i\)};
\foreach \x in {.38,4.48,5.24,6,8.58,9.34}
  \node at (\x,1.035) {\(\boldsymbol{\times}\)};
\foreach \x/\y in {1.14/1.035,1.90/.345,2.66/.345,6.76/.345,10.10/1.035,10.86/1.035}
  \node[newmark] at (\x,\y) {\(\boldsymbol{\times}\)};
\node at (5.62,-.54) {Positions covered by extra crosses so far};
\foreach \y/\i in {-1.12/1,-1.77/2}
  \node[left] at (-.1,\y) {Row \(\i\)};
\foreach \x/\y/\n in {1.52/-1.12/2,1.14/-1.77/3,1.9/-1.77/4,
  6.38/-1.77/8,9.72/-1.12/11,10.48/-1.12/12}
  \node[slot,draw=warm,fill=warm!8,text=warm] at (\x,\y) {\(\mathbf{\n}\)};
\foreach \x/\y/\n in {5.62/-1.12/2,4.86/-1.77/3,5.62/-1.77/4,
  8.96/-1.12/2,8.96/-1.77/3,9.72/-1.77/4,10.48/-1.77/8}
  \node[slot] at (\x,\y) {\(\n\)};
\end{tikzpicture}
\figcap{\label{allocation}Plain crosses are compulsory. Each
circled cross adds its column number to the boxes below.
Each row has one box for every extra cross allowed so far.
An earlier column number still occupies a box in every
later batch.}
\end{diagramfigure}
\end{samepage}

Read Figure~\ref{allocation} from left to right. In the
first batch the compulsory cross covers column \(1\).
Three columns remain, and we have just enough extra crosses
to cover them. Put one in the first row of column \(2\)
and the other two in the second row of columns \(3\)
and \(4\).

In the second batch the three compulsory crosses take
care of columns \(5,6,7\), leaving only column \(8\).
Notice that the box belonging to the first row still
contains the number \(2\). As we saw in
Figure~\ref{reservefig}, the first row is allowed only
one extra cross through the end of the second batch,
and we have already used it. The second row, however,
has gained another box. We can therefore put a cross
in column \(8\) of that row.

Finally, the two compulsory crosses in the third batch
cover columns \(9\) and \(10\). The first row can now
accommodate two more extra crosses, just enough to
cover columns \(11\) and \(12\).

\begin{samepage}
The three batches used \(3,1,2\) extra crosses. Their running
totals \(3,4,6\) equal the allowances \(E(1),E(2),E(3)\),
yet we have covered every column. This is why the inequality
in~\eqref{criterion} must be strict.\par
\end{samepage}

\begin{samepage}
\paragraph{A box that arrives too late.}
Suppose now that the second row may use only two crosses
through batch \(2\). It receives its third box in batch \(3\).
We still have six boxes in all. To see what the delay costs us,
keep the compulsory crosses where they are and draw only
the columns that need an extra cross. This time draw each
box just once, in the batch in which it first becomes
available.\par\nopagebreak

\begin{diagramfigure}
\centering
\begin{tikzpicture}[x=1cm,y=1cm]
\tikzset{position/.style={circle,draw=tealink,minimum size=.65cm,
  inner sep=0pt,fill=tealink!6},
  place/.style={rounded corners=1.5pt,minimum width=.72cm,minimum height=.54cm,
    draw=muted,inner sep=0pt,fill=white}}
\foreach \x/\b in {1.65/1,5.15/2,8.65/3}
  \node at (\x,2.75) {\textbf{Batch \b}};
\foreach \x in {3.4,6.9}
  \draw[muted!70,densely dashed] (\x,-.47)--(\x,3.06);
\node[left] at (-.12,1.99) {Column};
\node[left] at (-.12,.76) {New boxes in row \(1\)};
\node[left] at (-.12,0) {New boxes in row \(2\)};
\foreach \x/\y/\c in {.59/.76/2,1.65/0/3,2.71/0/4,7.59/.76/11,8.65/.76/12}{
  \draw[tealink,thick] (\x,1.99)--(\x,\y);
  \node[position] at (\x,1.99) {\(\c\)};
  \node[place] at (\x,\y) {\(\c\)};}
\node[position,draw=warm,fill=warm!9,text=warm] at (5.15,1.99) {\(\mathbf{8}\)};
\node[text=warm] at (5.15,1.27) {Clear};
\node[place,draw=warm,fill=warm!9] at (9.71,0) {};
\node[left,text=warm] at (9.23,0) {Unused};
\end{tikzpicture}
\figcap{\label{latebox}A line joins a column to the box used
for its extra cross. The unused box belongs to the second row.
Using it for column \(8\) would put a third cross in that row
one batch too soon.}
\end{diagramfigure}
\end{samepage}

In Figure~\ref{latebox} it is column \(8\) that stays clear.
We could cover it by moving the cross from column \(7\)
one place to the right. This would merely leave column \(7\)
clear instead. The first two batches
together still need four extra crosses, whereas
\[
   E(2)=e_1(2)+e_2(2)=1+2=3.
\]
Thus every legal table leaves at least one of the first eight
columns clear. Comparing the final totals alone would miss
this obstruction, since \(E(3)=6\) in both examples.

\paragraph{The connection with bipartite matching.}
Figure~\ref{latebox} shows one way of placing the crosses.
To see why \emph{every} arrangement must leave a column
clear among the first eight, let us draw all the choices
at once.

Imagine erasing the lines in Figure~\ref{latebox} and the
numbers inside the boxes. A column may use any box that
has appeared by the end of its batch. The three boxes that
appeared in the first batch are therefore open to columns
in either of the first two batches. Call these shared boxes
\(S_1,S_2,S_3\). The boxes that appear in the third batch
come too late for any of the eight columns.

Now put the compulsory crosses back into the picture. The
one in the first batch could have gone into any of columns
\(1\) to \(4\). Think of it as providing a single place \(A\)
reserved for that batch. In the same way the three compulsory
crosses in the second batch give us three places \(B_1,B_2,B_3\)
reserved for columns \(5\) to \(8\).

\begin{diagramfigure}
\centering
\begin{tikzpicture}[x=1cm,y=1cm]
\tikzset{candidate/.style={circle,draw=tealink,fill=tealink!6,
    inner sep=0pt,minimum size=.68cm},
  space/.style={draw=muted,rounded corners=1.5pt,inner sep=0pt,
    minimum width=.85cm,minimum height=.61cm,fill=white}}
\foreach \i/\x in {1/0,2/1.8,3/3.25,4/4.7,5/6.55,6/8,7/9.45,8/10.9}{
  \coordinate (c\i) at (\x,2.74);
  \coordinate (p\i) at (\x,0);}
\foreach \i in {1,...,4}
  \foreach \j in {1,...,4}\draw[muted!48,line width=.43pt] (c\i)--(p\j);
\foreach \i in {5,...,8}
  \foreach \j in {2,...,7}\draw[muted!48,line width=.43pt] (c\i)--(p\j);
\foreach \i in {1,...,7}
  \draw[tealink,line width=1.25pt,preaction={draw=white,line width=3pt}]
    (c\i)--(p\i);
\draw[warm,dashed,line width=.9pt] (c8)--(p7);
\foreach \i in {1,...,7}\node[candidate] at (c\i) {\(\i\)};
\node[candidate,draw=warm,text=warm,fill=warm!9] at (c8) {\(\mathbf{8}\)};
\node[space] at (p1) {\(A\)};
\foreach \i/\j in {2/1,3/2,4/3}\node[space,draw=tealink,fill=tealink!6] at (p\i) {\(S_{\j}\)};
\foreach \i/\j in {5/1,6/2,7/3}\node[space] at (p\i) {\(B_{\j}\)};
\node[left] at (-.65,2.74) {Columns};
\node[left] at (-.65,0) {Places};
\foreach \l/\r/\b in {-.42/5.12/1,6.13/11.32/2}{
  \draw[muted] (\l,3.22)--(\l,3.35)--(\r,3.35)--(\r,3.22);
  \node at ({(\l+\r)/2},3.68) {Batch \(\b\)};}
\foreach \l/\r/\txt in {-.43/.43/{Batch \(1\) only},1.37/5.13/{Either batch},6.12/9.88/{Batch \(2\) only}}{
  \draw[muted] (\l,-.44)--(\l,-.57)--(\r,-.57)--(\r,-.44);
  \node at ({(\l+\r)/2},-.91) {\txt};}
\end{tikzpicture}
\figcap{\label{matchpicture}Each line joins a column to a place it may
use. The seven heavy lines use all seven places, leaving
column \(8\) unmatched.}
\end{diagramfigure}

Figure~\ref{matchpicture} is a \emph{bipartite graph}. Its
points fall into two sets, the columns above and the places
below, and every edge joins one set to the other. The heavy
edges form a \emph{matching}, a selection of edges no two
of which share an endpoint. Thus each of columns \(1\) to
\(7\) has a place of its own. Follow the dashed edge from column \(8\) to \(B_3\).
To use it we must give up the edge joining \(7\) to \(B_3\).
This is the move we made in the table. We might try a longer
sequence of exchanges, but matching all eight columns would
still require eight distinct places. There are only seven.

\paragraph{Matching an arbitrary list.}
In Figure~\ref{matchpicture} we could match the first seven
positions, but adding the eighth left us one place short.
We can use the same idea to test any proposed list \(H\),
regardless of how many batches it meets. Draw a circle for each position, as before. This time,
only the circles belonging to \(H\) need a place of their own.

Each batch has two ways of covering a listed position.
Consider first the compulsory crosses. By Lemma~\ref{local},
these can cover any \(\min(n_t,p_t)\) positions in batch
\(t\). We may therefore give the batch \(p_t\) places of
its own. Since any position in the batch may occupy any
one of these places, we join every circle in the batch
to every reserved place belonging to it.

Whereas a reserved place belongs to a single batch,
an allowance for an extra cross that goes unused in
one batch remains available in all subsequent batches.
To express this in our drawing, we arrange the shared
boxes in a single row, adding new ones to the right
as the allowance increases. By the time we reach
batch \(t\), we shall have drawn \(E(t)\) boxes,
to each of which we join every circle in that batch. The sets of shared boxes are thus \emph{nested},
since a shared box available in one batch is also
available in every later batch.

\begin{samepage}
\paragraph{Why we use the reserved places first.}
Two places may serve one column equally well, yet only
one of them may be of any use to the next column.

To see how this happens, return to Figure~\ref{matchpicture}
and leave column \(2\) off the list, freeing the shared box
\(S_1\). Keep the five heavy edges from columns \(3\) to \(7\)
and let us choose again where to put column \(1\). Of the
two places left, \(A\) and \(S_1\), column \(1\) may use
either, whereas column \(8\) can use only \(S_1\), since
\(A\) is reserved for the first batch.\par\nopagebreak

\begin{diagramfigure}
\centering
\begin{tikzpicture}[x=1cm,y=1cm]
\tikzset{col/.style={circle,draw=tealink,fill=tealink!6,
    minimum size=.66cm,inner sep=0pt},
  place/.style={draw=muted,rounded corners=1.5pt,
    minimum width=.85cm,minimum height=.6cm,inner sep=0pt,fill=white},
  chosen/.style={tealink,line width=1.25pt}}
\foreach \k/\x in {0/0,1/4.65,2/9.30}{
 \begin{scope}[shift={(\x,0)}]
  \draw[muted!55,thin] (0,0)--(0,1.85)--(2.05,0)--(2.05,1.85);
  \ifnum\k=0
    \draw[chosen] (0,1.85)--(2.05,0);
  \else
    \draw[chosen] (0,1.85)--(0,0);
  \fi
  \ifnum\k=2 \draw[chosen] (2.05,1.85)--(2.05,0);\fi
  \node[col] at (0,1.85) {\(1\)};
  \ifnum\k=2
    \node[col] at (2.05,1.85) {\(8\)};
  \else
    \node[col,draw=warm,fill=warm!9,text=warm] at (2.05,1.85) {\(8\)};
  \fi
  \node[place] at (0,0) {\(A\)};
  \node[place,draw=tealink,fill=tealink!6] at (2.05,0) {\(S_1\)};
 \end{scope}}
\foreach \x in {2.75,7.4}\draw[arr] (\x,.93)--++(1.2,0);
\node at (1.025,-.75) {\(8\) has no place};
\node at (5.675,-.75) {Move \(1\) to \(A\)};
\node at (10.325,-.75) {Give \(S_1\) to \(8\)};
\end{tikzpicture}
\figcap{\label{exchange}Only the two remaining columns and places
are shown. Thin lines show possible choices and heavy lines show
the edges in use. Moving one edge frees the only place left
that column \(8\) can use.}
\end{diagramfigure}
\end{samepage}

In the left-hand drawing of Figure~\ref{exchange}, column
\(1\) has taken \(S_1\). Although \(A\) is empty, there is
no edge joining it to column \(8\). Follow the lower end
of the heavy edge as it moves from \(S_1\) to \(A\) in the
middle drawing. Column \(1\) still has a place of its own,
but it has given up the one place that column \(8\) could
use. We can now complete the matching on the right.

The same exchange lets us rearrange any full matching of
the list. Whenever a position occupies a shared box while
a place reserved for its batch stands empty, we may move
the lower end of its edge to that place without disturbing
any other assignment. Since each move frees one shared box
and occupies none of the others, the process must come to
an end. By then every batch has either filled its reserved
places or accommodated all its listed positions in them.

We can now count how many shared boxes we need. Of the
\(h_t\) listed positions in batch \(t\), at most \(p_t\)
can use reserved places, leaving at least
\(x_t=(h_t-p_t)_+\) in need of shared boxes. The exchange
shows that we can attain this minimum in every batch at
once whenever a full matching exists.

To see why a single count suffices for the first \(j\)
batches, draw a vertical line with the first \(E(j)\)
shared boxes to its left and all the others to its right.
Since the sets of shared boxes are nested, no edge from
any of these batches can reach a shared box to the right
of the line. We must therefore find room on the left for
at least \(\sum_{t=1}^j x_t\) positions.

\begin{samepage}
Conversely, suppose the demand fits at every stage. As we
work through the batches in order, let the line move to
the right whenever new boxes become available. In each
batch we use the reserved places first and take the
remaining places from the row of shared boxes, starting
at the first unused box. By the time we reach batch \(j\), we have filled the
first \(\sum_{t=1}^{j-1}x_t\) shared boxes from left to right.
The next \(x_j\) boxes lie to the left of the line,
since \(\sum_{t=1}^j x_t\le E(j)\). Every position in batch
\(j\) has an edge to every one of these boxes, so we can
make the new assignments without changing any earlier one.
Thus
\[
 \boxed{\displaystyle
 H\text{ can be matched in full}
 \quad\Longleftrightarrow\quad
 \sum_{t=1}^j x_t\le E(j)
 \quad\text{for every }1\le j\le T.}
\]
By~\eqref{criterion}, a list is universal exactly when
it cannot be matched in full.\par
\end{samepage}

\begin{samepage}
\paragraph{Testing a list and finding a shortest one.}
In Figure~\ref{matchpicture} we found eight positions that
could not be matched in full. On omitting column \(2\), we
were able to match the remaining seven, as we saw in
Figure~\ref{exchange}. To conclude that eight is the least
possible length of a universal list, however, we would have
to show that \emph{every} shorter list can be matched in full.

When we test a proposed list \(H\), the positions have already
been chosen for us, so we need only compare the two running
totals above. For an arbitrary bipartite graph we can
test for a full matching by working directly with the
drawing. Imagine erasing the circles outside \(H\)
and the edges leading from them, leaving all the places
in the drawing. Each edge of a matching now accounts for a
different position in \(H\), so we need only find how many
edges a matching can have. If the largest possible number
is \(|H|\), the whole list can be matched. When the graph
is given explicitly, the algorithm of \citet{hopcroftkarp}
finds a matching of maximum size in polynomial time.\par
\end{samepage}

\begin{samepage}
\paragraph{The connection with transversal matroids.}
When we seek a shortest universal list, we must decide
for ourselves which circles to keep. Our aim is to keep
as few as possible while ensuring that every matching
leaves at least one of them without a place.

In matroid theory the sets of positions that can be matched
in full are called the \emph{independent sets} of the
\emph{transversal matroid} defined by the graph. Its
\emph{girth} is the size of a smallest set that cannot be
matched in full, when such a set exists. Theorem~18 of~\citep{spark}
shows that computing the girth from an arbitrary bipartite
graph is \mbox{NP-hard}.

For our graphs, the nesting of the shared boxes tells us
where to look. In Figure~\ref{matchpicture} the first two
batches together needed four shared boxes when only three
were available. By~\eqref{criterion}, every universal list
must produce a shortage of this kind somewhere. We can
therefore choose a batch \(j\) and ask how few positions
from the first \(j\) batches would force us to use at least
\(E(j)+1\) shared boxes. In Section~\ref{knapsack} we shall
solve this problem for each \(j\) in turn and take the
least of the resulting lengths.\par
\end{samepage}

\subsection{How the staircase reveals a shortage of shared boxes}\label{staircase}
Suppose that after filling the reserved places we still
need \(1,3,2,1\) shared boxes in four successive batches.
One box becomes available in the first batch, two more
in the second, three more in the third and the last in
the fourth. The final count gives seven positions and
seven boxes. Yet the first two batches alone need four
boxes, and only three have appeared in time.

To keep track of when each position enters the count, give
it one unit of height for every running total in which it
occurs. A position in the first batch appears in all four
totals, one in the second appears in three, and so on.
These heights are the \emph{weights} in Figure~\ref{layers}.

\begin{diagramfigure}
\centering
\begin{tikzpicture}[x=.65cm,y=.65cm]
\tikzset{outline/.style={tealink,line width=.85pt},
    cut/.style={tealink!75,thin},room/.style={warm,densely dashed,line width=1.1pt}}
\def\stairpath{(0,0)--(0,4)--(1,4)--(1,3)--(4,3)--(4,2)--(6,2)--(6,1)--(7,1)--(7,0)--cycle}
\node at (3.5,5.25) {\textbf{By columns}};
\fill[tealink!9] \stairpath;
\foreach \x/\h in {1/3,2/3,3/3,4/2,5/2,6/1}\draw[cut] (\x,0)--(\x,\h);
\draw[outline] \stairpath;
\foreach \a/\b/\h/\t in {0/1/4/1,1/4/3/2,4/6/2/3,6/7/1/4}{
 \node[above,inner sep=2.5pt] at ({(\a+\b)/2},\h) {\(\h\)};
 \draw[thin,muted] ({\a+.06},-.16)--({\a+.06},-.34)--({\b-.06},-.34)--({\b-.06},-.16);
 \node at ({(\a+\b)/2},-.78) {\(\t\)};}
\node[left] at (-.04,-.78) {Batch};
\begin{scope}[shift={(9.4,0)}]
\node at (3.5,5.25) {\textbf{By layers}};
\fill[tealink!9] \stairpath;
\fill[warm!28] (3,2) rectangle (4,3);
\foreach \y/\r in {1/6,2/4,3/1} \draw[cut] (0,\y)--(\r,\y);
\draw[outline] \stairpath;
\draw[room] (1,4)--(1,3)--(3,3)--(3,2)--(6,2)--(6,1)--(7,1)--(7,0);
\foreach \y/\j/\x/\e in {3.5/1/1/1,2.5/2/4/3,1.5/3/6/6,.5/4/7/7}{
 \node[left] at (-.06,\y) {\(j=\j\)};
 \node at (8.05,\y) {\(\x\)};
 \node at (9.62,\y) {\(\e\)};}
\node at (8.05,4.42) {\(X_j\)};
\node at (9.62,4.42) {\(E(j)\)};
\draw[arr,warm] (4.9,3.83) node[right,black] {one short} --(3.5,2.5);
\end{scope}
\end{tikzpicture}
\figcap{\label{layers}Each column on the left represents a
position needing a shared box. On the right, the width
\(X_j\) of layer \(j\) gives the number of such positions
through batch \(j\). The dashed edge marks the allowance
\(E(j)\). The shaded square lies beyond it.}
\end{diagramfigure}

Follow the first column across to the drawing on the right.
It passes through all four layers, whereas the next three
columns reach only the bottom three. Thus, reading the
layers from the top down, we recover the four running
totals \(1,4,6,7\). The two ways of measuring the area give
\[
 \underbrace{4\cdot1+3\cdot3+2\cdot2+1\cdot1}_{\text{by columns}}
 =18=
 \underbrace{1+4+6+7}_{\text{by layers}}.
\]
The area up to the dashed edge is only \(1+3+6+7=17\).
The difference is the shaded square in the second layer,
where four positions compete for three boxes. The bottom
layer alone gives no hint of the shortage, for there the
two edges meet at \(7\).

\paragraph{What the weights certify.}
The same two readings underlie the staircase argument for
primes~\citep{one}. Here we are free to vary the heights
so long as earlier batches stand at least as high as later
ones. In batch \(t\) let \(x_t\) be the number of positions
still needing a shared box, as before. Give all \(x_t\)
columns the same real height \(z_t\), where
\(z_1\ge\cdots\ge z_T\ge z_{T+1}=0\).

Take a horizontal cut strictly between \(z_{j+1}\) and
\(z_j\). It passes through every column from the first
\(j\) batches and misses all the later ones. The layer
therefore has width \(X_j=\sum_{t=1}^j x_t\) and thickness
\(z_j-z_{j+1}\). Equal successive heights give a layer of
zero thickness. Measuring the area by columns and by layers
gives
\[
 \sum_{t=1}^T z_t x_t
     =\sum_{j=1}^T (z_j-z_{j+1})X_j.
\]
Replacing each width \(X_j\) by the allowance \(E(j)\)
gives the area up to the dashed edge. We call a choice of
heights a \emph{weighted certificate} for the list \(H\)
if the demand has the larger area, that is,
\[
 \sum_{t=1}^T z_t x_t
    >\sum_{j=1}^T (z_j-z_{j+1})E(j).
\]
Since every thickness is nonnegative, this inequality can
hold only if some layer of positive thickness extends beyond
the dashed edge. In that layer \(X_j>E(j)\), so
Theorem~\ref{certificate} tells us that \(H\) is universal.

Conversely, if we know where a shortage occurs, we can
make that layer the only one that counts. In
Figure~\ref{layers}, for instance, the heights \(1,1,0,0\)
leave a single layer of width \(4\) against an allowance
of \(3\). In general, whenever \(X_j>E(j)\), set the first
\(j\) heights to one and all the rest to zero. The only
drop in height occurs after batch \(j\), so the two areas
are just \(X_j\) and \(E(j)\).

Thus a list is universal if and only if \emph{some} choice
of heights gives a larger area of demand. To construct a
shortest such list, we can concentrate on one layer at a
time and ask how few positions will make it too wide.

\section{Constructing a shortest list}\label{knapsack}
Suppose that we have four shared boxes at our disposal.
How few positions can we put on a list and still be sure
that matching them would require a fifth box?

Consider the three batches in Figure~\ref{pay}. The first
has three reserved places, the second has none and the
third has one. If we choose two positions from the first
batch, both will fit into reserved places, leaving all
four shared boxes free. The same number of positions
chosen from the second batch would require two shared
boxes, whereas two chosen from the third would require
only one.

\begin{diagramfigure}
\centering
\begin{tikzpicture}[x=.7cm,y=.62cm]
\foreach \x/\n/\fee/\h/\t in {0/4/3/0/1,5.5/3/0/2/2,10/4/1/4/3}{
 \begin{scope}[shift={(\x,0)}]
 \node at (\n/2,1.74) {Batch \(\t\)};
 \foreach \i in {1,...,\n}{
   \ifnum\i>\fee
     \fill[tealink!13] (\i-1,0) rectangle (\i,1);
     \node[tealink] at (\i-.5,.5) {\(+1\)};
   \else
     \fill[warm!12] (\i-1,0) rectangle (\i,1);
     \node[warm] at (\i-.5,.5) {\(0\)};
   \fi
   \draw[thin,muted] (\i-1,0) rectangle (\i,1);}
 \ifnum\h>0
 \draw[line width=1.1pt,tealink] (0,-.18)--(0,-.38)--(\h,-.38)--(\h,-.18);
 \node[below] at (\h/2,-.39) {take \(\h\)};
 \else
 \node[below] at (\n/2,-.39) {skip};
 \fi
 \end{scope}}
\end{tikzpicture}
\figcap{\label{pay}Read each batch from the left. A \(0\)
uses a reserved place and a \(+1\) calls for one more shared
box. Of the six positions picked out by the brackets,
five carry a \(+1\).}
\end{diagramfigure}

The second batch is particularly attractive, since every
position we choose there calls for a shared box. Even so,
it contains only three positions. To make a demand for
five boxes we must take some positions from another batch,
and there we must first fill at least one reserved place.
Five positions alone can therefore never suffice.

The brackets in Figure~\ref{pay} show how to manage with
six. Taking all four positions in the third batch gives us
three \(+1\)'s at the cost of a single \(0\). We can then
pick up the two remaining \(+1\)'s in the second batch
without taking another \(0\). Here is one way in which this drawing can arise. Suppose
two tests must reject at least three positions in common
in the first batch and at least one in the third, with no
other lower bounds. The compulsory crosses then cover three
positions in the first batch, none in the second and one in
the third. These are the zeros in Figure~\ref{pay}.

Give each test the cumulative allowances \(5,5,6\). Subtracting
the cumulative numbers of compulsory crosses \(3,3,4\)
leaves room for two extra crosses in each row at every
stage. With two rows we have \(E(1)=E(2)=E(3)=4\).
The five shared boxes demanded by our list of six therefore
exceed the allowance by one, as required by~\eqref{criterion}.

\paragraph{The cost of using a batch.}
As we move from left to right across a batch in
Figure~\ref{pay}, each square tells us how much the demand
for shared boxes increases when we add that position to
our list. In the third batch, for instance, the first
position takes the one reserved place, so its square
carries a \(0\). Each further position needs a shared
box and therefore carries a \(+1\). Since we may permute
the columns within a batch, choosing any \(h_t\) positions
has the same effect as taking the first \(h_t\) squares.

Of these \(h_t\) positions, \(\min(h_t,p_t)\) can use
reserved places and the remaining \(x_t=(h_t-p_t)_+\)
need shared boxes. The subscript \(+\) tells us to replace
a negative difference by zero. If there are more reserved
places than positions on our list in this batch, we need
no shared boxes at all.

The greatest demand we can obtain from batch \(t\) occurs
when we take all \(n_t\) positions. We call this number
the \emph{capacity} of the batch and write
\[
                 g_t=(n_t-p_t)_+.
\]
When \(p_t\ge n_t\), the entire batch fits into its
reserved places and its capacity is zero. Otherwise,
to reach the first \(+1\) we must take all \(p_t\)
preceding zeros. We call the number of these zeros
the \emph{cost} of using the batch.

\begin{samepage}
Suppose we wish to collect \(q\) squares marked \(+1\)
from the first \(j\) batches. Those \(q\) positions must
themselves appear on our list. What we can vary is the
number of zeros we take along with them. If we choose a
set \(S\) of batches, their combined capacity
\(\sum_{t\in S}g_t\) must be at least \(q\). For any
nonnegative integer \(q\), the least cost of such a choice is
\[
 F_j(q)=\min\left\{\sum_{t\in S}p_t \ \middle|\
 S\subseteq\{1,\ldots,j\},\quad \sum_{t\in S}g_t\ge q\right\}.
\]
\end{samepage}
\noindent If no such set exists, put \(F_j(q)=+\infty\). In
Figure~\ref{pay} the first two batches contain only four
\(+1\)'s, so \(F_2(5)=+\infty\). With the third batch
available, \(F_3(5)=1\) and our list has length \(5+F_3(5)=6\).

To force a shortage by batch \(j\) we need one more shared
box than the \(E(j)\) available. We may choose where the
shortage occurs, so we compare the lengths for all \(j\).

\begin{thm}[Length of a shortest universal list]\label{min}
Under the promises~\eqref{promises}, suppose a legal table
exists. Let \(q_j=E(j)+1\) and define
\begin{equation}\label{minimum}
                   L=\min_{1\le j\le T}\{q_j+F_j(q_j)\}.
\end{equation}
If \(L\) is finite, the shortest universal list has length
\(L\). If \(L=+\infty\), some legal table rejects every
candidate.
\end{thm}
\begin{proof}
\emph{Why every universal list needs at least \(L\) positions.}
For a universal list \(H\), Theorem~\ref{certificate} gives
a \(j\) with \(\sum_{t=1}^j x_t>E(j)\). Since both sides are
integers, the demand is at least \(q_j\).

Among the first \(j\) batches, let \(S\) consist of those
for which \(h_t>p_t\). These are just the batches in which
we have taken at least one \(+1\). Since \(x_t\le g_t\)
and \(x_t=0\) for the other batches in this prefix,
\[
 \sum_{t\in S}g_t\ \ge\ \sum_{t\in S}x_t
     =\sum_{t=1}^j x_t\ \ge\ q_j.
\]
Thus \(S\) is among the choices in the definition of
\(F_j(q_j)\). Each batch in \(S\) contributes \(p_t\)
zeros as well as its \(x_t\) units of demand. Counting
just the positions of \(H\) in these batches gives
\[
 |H|\ \ge\ \sum_{t\in S}h_t
     =\sum_{t\in S}p_t+\sum_{t\in S}x_t
     \ \ge\ F_j(q_j)+q_j\ \ge\ L.
\]

\emph{Constructing a list of length \(L\).}
Suppose \(L\) is finite. Choose \(j\) attaining the minimum
in~\eqref{minimum} and a set \(S\) attaining \(F_j(q_j)\).
As in Figure~\ref{pay}, start with the last batch of \(S\)
and work backwards. If \(r\) units of demand are still
needed when we reach batch \(t\), take \(a_t=\min(r,g_t)\)
units from it. We can never overshoot the target. If we
fell short, we would have used the full capacity of every
batch in \(S\), contradicting \(\sum_{t\in S}g_t\ge q_j\).

If we take \(a_t>0\) units from batch \(t\), put its first
\(p_t+a_t\) positions on the list. Since \(0<a_t\le g_t\), we have
\(p_t+a_t\le n_t\), so these positions exist. Omit every batch from which we take
no units. The resulting list requires \(q_j=E(j)+1\)
shared boxes through batch \(j\), so it is universal
by~\eqref{criterion}. Its length is at most
\(q_j+\sum_{t\in S}p_t=L\), and the lower bound just proved
shows that it has length exactly \(L\).

\emph{When no universal list exists.}
If \(L=+\infty\), the first part of the proof rules out
every finite universal list. In particular, the list of
all \(N\) positions fails to be universal. By definition,
there is then a single legal table in which every one of
those positions is rejected.
\end{proof}

\subsection{Computing a shortest list by dynamic programming}\label{dp}
A direct search for \(F_{100}(q)\) would have us examine
\(2^{100}\) subsets of a hundred batches. Much of the
work would be repeated. Suppose, for instance, that two
different choices among the last ten batches each leave
us three \(+1\)'s to find in the first ninety. Whatever
we have spent so far, the least additional cost in both
cases is \(F_{90}(3)\). If we enter that cost in a table,
we can use it every time we have three \(+1\)'s left to
find in those ninety batches. This is the idea of
\emph{dynamic programming}.

Consider again the five \(+1\)'s we wanted in
Figure~\ref{pay}. If we leave out the third batch, we
must find all five in the first two batches, which between
them have only four. If we use the third batch, we take
one \(0\) followed by three \(+1\)'s. We can then get
the remaining two in the second batch at no further cost.
In terms of the number of zeros we take, the comparison is
\[
 F_3(5)=\min\{F_2(5),\,1+F_2(2)\}
       =\min\{+\infty,\,1+0\}=1.
\]

The same two choices give us the whole table. Each entry
\(F_j(q)\) records the least cost of obtaining \(q\) units
of demand from the first \(j\) batches. Leaving out batch
\(j\) gives the entry immediately above it, \(F_{j-1}(q)\).
Including it costs \(p_j\) and supplies up to \(g_j\) units.
Once we have taken the \(p_j\) zeros, each further position
in the batch contributes a \(+1\) without adding another
zero. We may therefore take all \(g_j\) units, stopping
sooner if we reach \(q\). The demand left over is \((q-g_j)_+\), which is
zero if the batch alone suffices. Hence
\[
 F_j(q)=\min\left\{F_{j-1}(q),\,
             p_j+F_{j-1}\bigl((q-g_j)_+\bigr)\right\}.
\]
With no batches we can meet only a demand of zero, so
\(F_0(0)=0\) and \(F_0(q)=+\infty\) for \(q>0\).
If we think of batch \(j\) as an item of cost \(p_j\)
and capacity \(g_j\), we are seeking the cheapest collection
whose capacity reaches \(q\). This is the \emph{minimum
knapsack} problem~\citep{minpack}.

\begin{diagramfigure}
\centering
\begin{tikzpicture}[x=1.35cm,y=.77cm]
\tikzset{entry/.style={minimum width=1.00cm,minimum height=.54cm,inner sep=1pt},
 used/.style={entry,rounded corners=2pt,draw=tealink,fill=tealink!7,thick},
 skipped/.style={entry,rounded corners=2pt,draw=muted,dashed}}
\node at (-1,1) {\(j\)};
\foreach \q in {0,...,5} \node at (\q,1) {\(q=\q\)};
\draw[muted] (-1.46,.53)--(5.50,.53);
\draw[muted] (-.5,1.35)--(-.5,-4.4);
\foreach \j/\y in {0/0,1/-1,2/-2,3/-4} \node at (-1,\y) {\(\j\)};
\foreach \q in {0,...,5}{
 \ifnum\q=0 \node at (\q,0) {\(0\)};
 \else \node at (\q,0) {\(+\infty\)};\fi}
\foreach \q/\v in {0/0,1/3,2/+{\infty},3/+{\infty},4/+{\infty},5/+{\infty}}
 \node at (\q,-1) {\(\v\)};
\foreach \q/\v in {0/0,1/0,3/0,4/3} \node at (\q,-2) {\(\v\)};
\node[used] (take) at (2,-2) {\(0\)};
\node[skipped] (skip) at (5,-2) {\(+\infty\)};
\foreach \q/\v in {0/0,1/0,2/0,3/0,4/1} \node at (\q,-4) {\(\v\)};
\node[used] (answer) at (5,-4) {\(1\)};
\draw[arr,muted,dashed] (skip.south)--(answer.north);
\draw[arr,tealink,thick,rounded corners=3pt]
 (take.south)--(2,-3)--(4.45,-3)--(answer.north west);
\node[fill=white,inner sep=2pt] at (3.24,-3) {add \(1\)};
\end{tikzpicture}
\figcap{\label{costtable}The costs for Figure~\ref{pay}.
To fill the last square, look one row up. Skipping batch
\(3\) keeps us in column \(5\), where the demand is
impossible. Using it takes us three columns to the left,
where the previous cost is zero. We add the cost of one
reserved place.}
\end{diagramfigure}

\paragraph{Reading the choices backwards.}
As we fill each square, we record which choice gave the
smaller cost, skipping the batch in case of a tie.
In row \(j\) we need the entry in column \(q_j=E(j)+1\)
to evaluate~\eqref{minimum}. If \(q_j>N\) we can pass
over that row in the comparison, since even the full list
of \(N\) positions cannot demand that many shared boxes.

If the minimum is finite, start at a square \(F_j(q_j)\)
for which \(q_j+F_j(q_j)=L\). At a square \(F_t(q)\)
where we skipped the batch, move straight up. Where we
used it, take the first \(p_t+\min(q,g_t)\) positions of
batch \(t\) and move up to column \((q-g_t)_+\).
Stop when the demand reaches zero. In
Figure~\ref{costtable} the first move takes us from
\(F_3(5)\) to \(F_2(2)\), putting four positions from
batch \(3\) on the list. The next move takes us to
\(F_1(0)\) and adds two positions from batch \(2\).
We have recovered the six positions in Figure~\ref{pay}.

\subsection{Why the size of the input matters}\label{inputsize}
Once we know the counts from Section~\ref{profile}, each
square in the table takes a constant number of arithmetic
operations and comparisons. With \(T\) batches and columns
\(q=0,\ldots,N\), the calculation takes \(O(TN)\) such
operations. If the candidates are listed one by one, the
input already contains \(N\) entries.

Suppose instead that we describe a batch by writing down
its size in binary. A batch of \(2^{30}\) candidates takes
just \(31\) bits to describe in this way, yet a single
row of our table would have over a billion entries.
An algorithm whose running time is polynomial in the
numerical values of the data and the input length is
called \emph{pseudopolynomial}. The table gives us such
an algorithm. The next result explains the difficulty of
finding one whose running time is polynomial in the number
of bits alone.

\begin{prop}[Binary input]\label{weak}
Suppose the batch sizes, cumulative bounds and nonzero
group requirements in~\eqref{promises} are listed explicitly,
with all numbers given in binary. Given a nonnegative integer
\(b\) in binary, consider the problem of deciding whether
both of the following conditions hold.
\begin{enumerate}
\item At least one legal table exists.
\item Some list of at most \(b\) positions is universal.
\end{enumerate}
This problem is weakly \mbox{NP-complete}, even for a single test.
\end{prop}
\begin{proof}
\emph{Checking a proposed solution.}
To prove membership in \(\mathrm{NP}\), we must show that
the answer is yes exactly when a suitable certificate
passes our checks. Both the length of the certificate and
the time needed to check it must be bounded by polynomials
in the number of input bits.

We first check that a legal table exists by testing
\(d_{it}\le n_t\) and \(D_i(t)\le B_i(t)\) for every row
and batch, as in Section~\ref{reserve}. To certify the
second condition we might try writing down a universal
list. As the example of \(2^{30}\) positions suggests,
the list itself could be very long. Since positions within
a batch are interchangeable, we can instead give just the
number \(h_t\) of positions chosen from each batch.
We check that \(0\le h_t\le n_t\) for every \(t\), that
\(\sum_t h_t\le b\), and that
\[
          \sum_{t=1}^j(h_t-p_t)_+>E(j)
          \quad\text{for some }1\le j\le T.
\]
By Theorem~\ref{certificate}, the counts of any universal
list of the required length pass these checks. Conversely,
if the counts pass, taking the first \(h_t\) positions of
each batch gives such a list.

Even if two tests must reject a billion candidates in
common, a single edge labelled with that number records
the requirement. More generally, a group of \(k\) tests
contributes only \(k-1\) edges to the calculation, whatever
the weight. In each batch we compute the row maxima
\(d_{it}\) from the listed groups and process the star edges
in decreasing order of weight, retaining an edge whenever
it joins two different components. By~\eqref{charge},
subtracting the total retained weight from \(\sum_i d_{it}\)
gives \(p_t\) without drawing the individual heights.
For each row, a forward sum gives the compulsory counts
\(D_i(t)\), and a backward scan of \(B_i(t)-D_i(t)\)
gives the successive minima in~\eqref{spare}. Adding these
minima over the rows gives \(E(t)\). Thus we can check the
certificate in polynomial time without expanding the
batches. The intermediate sums have polynomial bit length,
and each \(h_t\) needs at most as many bits as \(n_t\).
This proves membership in \(\mathrm{NP}\).

\emph{Encoding Subset Sum.}
We now reduce \textsc{Subset Sum}, the \mbox{NP-hard} problem
described in \mbox{Section~1} of~\citep{bringmann}, to our decision problem.
Given positive integers \(w_1,\ldots,w_T\) and a positive
target \(Q\), we wish to decide whether some of these
integers add up to \(Q\), using each index at most once.
Each weight must be taken in full or left out, whereas
a list may include just part of a batch. We shall choose
the length bound so that any universal list that takes
only part of a batch exceeds it.

Use a single test and give batch \(t\) twice as many
positions as its weight. Require the test to reject at
least half of them, allowing a total of \(Q-1\) extra
crosses across all the batches. Thus
\[
 n_t=2w_t,\qquad L_{\{1\},t}=w_t,\qquad
 B_1(t)=\sum_{u=1}^t w_u+Q-1.
\]
Rejecting exactly \(w_t\) positions in each batch gives a
legal table. Since there is only one row, its \(w_t\)
compulsory crosses in batch \(t\) cover \(w_t\) distinct
positions. Thus \(p_t=g_t=w_t\), giving us \(w_t\) zeros
followed by \(w_t\) squares marked \(+1\) in the notation of
Figure~\ref{pay}.

Since \(B_1(t)-D_1(t)=Q-1\) for every \(t\), each prefix
has the same \(Q-1\) shared boxes. The demand never
decreases, so it suffices to check the last prefix in
Theorem~\ref{certificate}. A list is therefore universal
exactly when it contains at least \(Q\) squares marked
\(+1\).

\emph{Why the list must take whole batches.}
Consider a batch of weight \(3\). As before, we may take
the listed positions from the left. In the middle drawing
of Figure~\ref{pairbatch} we have taken five squares.
Starting at the dividing line between the two halves,
pair the first \(+1\) with the nearest \(0\), the second
with the next \(0\), and so on. One \(0\) is left over.

\begin{diagramfigure}
\centering
\begin{tikzpicture}[x=.62cm,y=.62cm]
\foreach \k/\dx/\h/\title in {0/0/0/Take none,1/7.55/5/Take five,2/15.10/6/Take all six}{
 \begin{scope}[shift={(\dx,0)}]
 \node at (3,3.00) {\textbf{\title}};
 \foreach \i in {1,...,6}{
   \ifnum\i<4 \def\val{0}\def\shade{warm}\else
     \def\val{+1}\def\shade{tealink}\fi
   \ifnum\i>\h
     \draw[muted!55,densely dashed] (\i-1,0) rectangle (\i,1);
     \node[text=muted!80] at (\i-.5,.5) {\(\val\)};
   \else
     \draw[fill=\shade!14,draw=muted] (\i-1,0) rectangle (\i,1);
     \node at (\i-.5,.5) {\(\val\)};
   \fi}
 \ifnum\h>0
   \draw[tealink,thick] (2.5,1) .. controls (2.5,1.62) and (3.5,1.62) .. (3.5,1);
   \draw[tealink,thick] (1.5,1) .. controls (1.5,2.28) and (4.5,2.28) .. (4.5,1);
 \fi
 \ifnum\h=6
   \draw[tealink,thick] (.5,1) .. controls (.5,2.92) and (5.5,2.92) .. (5.5,1);
 \fi
 \ifnum\k=0 \node at (3,-.83) {No pairs};\fi
 \ifnum\k=1
   \draw[warm,thick] (0,0) rectangle (1,1);
   \draw[warm,thin] (.5,0)--(.5,-.38)--(1.2,-.69);
   \node at (3.37,-.83) {One unpaired \(0\)};
 \fi
 \ifnum\k=2 \node at (3,-.83) {Three pairs};\fi
 \end{scope}}
\end{tikzpicture}
\figcap{\label{pairbatch}A batch of weight \(3\). Shaded squares
belong to the list. Each arc pairs a selected \(+1\) with a
selected \(0\). Taking the sixth square completes the last pair.}
\end{diagramfigure}

For any weight \(w_t\), every selected \(+1\) has a
partner, since we must pass all the zeros before reaching
the first \(+1\). If we stop anywhere in the first half
after taking a square, we have only zeros. If we stop in
the second half before the end, we have all \(w_t\)
zeros and fewer than \(w_t\) partners for them. Thus
the \(x_t\) selected \(+1\)'s require at least \(2x_t\)
positions, with equality only when we take none of the
batch or all of it.

A universal list must contain at least \(Q\) pairs.
By setting \(b=2Q\) we leave just enough room for these
pairs. Indeed, if \(H\) is universal and meets the length
bound, then
\[
  2Q\ \ge\ |H|=\sum_{t=1}^T h_t
      \ \ge\ 2\sum_{t=1}^T x_t\ \ge\ 2Q.
\]
The two ends agree, so equality holds throughout. A single unpaired
zero in any batch would make the middle inequality strict.
Hence every batch we use is taken in full. Each such
batch contributes \(w_t\) units of demand, and together
they contribute exactly \(Q\). Their indices give the
required subset.

Conversely, if \(\sum_{t\in S} w_t=Q\), take every
position in the batches indexed by \(S\) and no others.
The resulting list has length \(2Q\) and demands \(Q\)
shared boxes. Only \(Q-1\) are available, so the list
is universal.

We can form the binary description of the instance in
polynomial time by doubling the weights and computing
their running sums, without writing down the individual
positions. This proves \mbox{NP-hardness}. Together with
membership in \(\mathrm{NP}\) and the pseudopolynomial
algorithm above, this gives weak \mbox{NP-completeness}.
\end{proof}

\section{Finding a clear column by interval counts}\label{find}
Suppose the promises allow us to construct a universal
list \(H\). Even before we see the table, we know that
one of the listed columns must be clear. How much
must we learn about the table to find a clear column on our list?

We could inspect the listed columns in turn, trying the
tests on each until we encounter a cross or run out of tests.
The questions introduced in Section~\ref{intro} allow us to
examine many columns at once. Choose any interval of consecutive
columns in the original table. An \emph{individual query} tells
us how many crosses a specified row has in the interval.
A \emph{joint query} tells us how many columns in the interval
have crosses in both of two specified rows. Each answer is
one integer. We count the questions separately from the time
it takes to answer them.

When we chose \(H\) in Section~\ref{knapsack}, only the
number \(h_t\) of positions taken from each batch mattered.
We can therefore take the first \(h_t\) columns of batch
\(t\). This makes the listed part of each batch a single
interval, even when the list as a whole has gaps.

\subsection{The principle behind the search}\label{halving}
Return to the eight integers of Figure~\ref{open}, using only
the original promises about divisibility by \(2\) and \(3\).
Each test rejects four integers, and at least one
integer fails both tests. Hence at most seven columns are
occupied. Suppose we ask about the first four columns and learn that each row has
two crosses there and that the rows have none in common.
The four crosses therefore occupy four distinct columns.
This leaves at most three occupied columns in the second half.

\begin{diagramfigure}
\centering
\begin{tikzpicture}[x=1.14cm,y=.68cm]
\draw[muted] (0,1.40)--(0,1.65)--(8,1.65)--(8,1.40);
\node at (4,2.13) {At most seven occupied columns};
\fill[tealink!12] (4,0) rectangle (8,1);
\foreach \i in {1,...,8}{
 \draw[muted] (\i-1,0) rectangle (\i,1);
 \node at (\i-.5,.5) {\(\i\)};}
\draw[thick,warm] (4,-.15)--(4,1.18);
\draw[muted] (0,-.26)--(0,-.50)--(3.88,-.50)--(3.88,-.26);
\draw[tealink,thick] (4.12,-.26)--(4.12,-.50)--(8,-.50)--(8,-.26);
\node at (1.94,-1.03) {\(2+2-0=4\) occupied};
\node[tealink] at (6.06,-1.03) {At most \(7-4=3\) occupied};
\end{tikzpicture}
\figcap{\label{firstsplit}We asked three questions about
columns \(1\) to \(4\). The answers tell us which half to
keep without a single question about columns \(5\) to \(8\).}
\end{diagramfigure}

If the first four columns had contained only three
occupied positions, we could have kept the left half
instead. In either case, the answers on the left suffice
to tell us which half to keep. What makes the argument in Figure~\ref{firstsplit} work
is that we can count occupied columns in each half
and add the two counts. The lengths add in the same way. Whenever two quantities add in this way and the
first falls short of the second on the whole interval,
it must fall short on at least one half. Otherwise adding
the counts for the two halves would give at least as much
of the first as of the second.

We shall use this argument twice. First we compare extra
crosses with the number needed to cover the list, until we
are left with a single batch. Within that batch we compare
an upper bound on the number of occupied columns with the
length of the interval, until we are left with a single
column.

\subsection{Finding a batch with too few extra crosses}\label{choosebatch}
Consider the six positions we chose in Figure~\ref{pay}.
We took none from the first batch, two from the second
and all four from the third. The second batch had no
reserved places and the third had one. Covering our list
would therefore require at least two extra crosses in the
second batch and at least three in the third. Only four extra crosses
are allowed in all.

Suppose the individual query results for the second batch
show one rejection in each row. As there
are no compulsory crosses in this batch, we have accounted
for two of the four extra crosses. At most two remain for
the third batch, where three would be needed.

\begin{diagramfigure}
\centering
\begin{tikzpicture}[x=.82cm,y=.62cm]
\foreach \dx/\n/\p/\h/\t in {0/4/3/0/1,5.75/3/0/2/2,10.5/4/1/4/3}{
 \begin{scope}[shift={(\dx,0)}]
 \node at (\n/2,2.66) {\textbf{Batch \t}};
 \foreach \i in {1,...,\n}{
   \ifnum\i>\h
     \draw[muted!60,densely dashed] (\i-1,0) rectangle (\i,1);
     \node[muted] at (\i-.5,.5) {\ifnum\i>\p \(+1\)\else \(0\)\fi};
   \else
     \ifnum\i>\p
       \draw[fill=tealink!13,draw=muted] (\i-1,0) rectangle (\i,1);
       \node at (\i-.5,.5) {\(+1\)};
     \else
       \draw[fill=warm!12,draw=muted] (\i-1,0) rectangle (\i,1);
       \node at (\i-.5,.5) {\(0\)};
     \fi
   \fi}
 \ifnum\h>0
   \draw[tealink,thick] (0,-.18)--(0,-.42)--(\h,-.42)--(\h,-.18);
 \fi
 \end{scope}}
\draw[warm,thick] (5.75,1.20)--(5.75,1.46)--(8.75,1.46)--(8.75,1.20);
\node[warm] at (7.25,1.92) {Query all three};
\node at (2,-1.02) {No demand};
\node at (6.75,-1.02) {Need \(2\)};
\node at (12.5,-1.02) {Need \(3\)};
\node at (6.75,-1.90) {Found \(1+1=2\)};
\draw[arr] (8.95,-1.90)--(10.43,-1.90);
\node[tealink] at (12.5,-1.90) {At most \(4-2=2\)};
\end{tikzpicture}
\figcap{\label{batchsplit}The lower brackets pick out the
list from Figure~\ref{pay}. The upper bracket includes one
more position. A cross there would still use up an allowance
that might otherwise be spent in batch \(3\).}
\end{diagramfigure}

Even if the two crosses in the second batch fell in the
same column, they would use up two allowances. At this
stage we can ignore coincidences altogether. We have
already located a batch in which a listed column must
be clear.

\paragraph{Finding such a batch in a longer list.}
Let \(h_t\) be the number of listed positions in batch
\(t\). As in Section~\ref{reserve}, write \(x_t\) for
the number of extra crosses needed to cover them after
using the \(p_t\) reserved places. Let \(y_t\) count the
extra crosses actually used in the \emph{whole} batch.
Thus
\[
 x_t=(h_t-p_t)_+,\qquad
 y_t=\sum_{i=1}^m\bigl(|R_{it}|-d_{it}\bigr).
\]
We know \(x_t\) from our choice of list. To measure the
sum of the \(y_t\)'s over consecutive batches, we ask
one individual question per row about the interval they
occupy and subtract the known compulsory counts.

Choose a prefix ending at \(j\) for which the list
satisfies~\eqref{criterion}. By the cumulative allowances
in~\eqref{spare},
\[
          \sum_{t=1}^j y_t\le E(j)<\sum_{t=1}^j x_t.
\]
Call a batch \emph{active} if \(x_t>0\). An inactive batch contributes zero to demand but may
contain extra crosses. Trimming such batches from either
end leaves the demand unchanged and can only reduce the
number of extra crosses.

If more than one active batch remains, divide the active
batches in order into two groups as nearly equal in size
as possible. Query the interval from the beginning of the
first batch of the left group to the end of its last batch.
Include any inactive batches in between, so that each row
requires just one query.

If the extra crosses in this interval fall short of its
demand, keep it. Otherwise the shortage must lie to its
right. We may again trim inactive batches from the ends,
including any gap between the two groups. Repeating this
procedure leaves one active batch \(t\) with
\[
                    y_t<x_t=h_t-p_t.
\]
By Lemma~\ref{local} at most \(p_t+y_t<h_t\) positions
in the entire batch are occupied. We can now confine
our search to its \(h_t\) listed positions.

\subsection{Using the forest to find a clear column}\label{choosecolumn}
Suppose that the four columns of batch \(3\) happen to
look like the last four columns of Figure~\ref{open}.
Number them \(1\) to \(4\) within the batch. The drawing
below lets us see the whole table for this batch, although
the search has access only to the answers on the right.
This arrangement is consistent with our earlier promises.
If both rows reject the same three positions in batch
\(1\), then each row has running totals \(3,4,6\),
within the allowances \(5,5,6\) of Section~\ref{knapsack}.

\begin{diagramfigure}
\centering
\begin{tikzpicture}[x=.90cm,y=.66cm]
\node at (2,3.65) {\textbf{Hidden columns}};
\foreach \i in {1,...,4} \node at (\i-.5,2.66) {\(\i\)};
\fill[tealink!11] (0,0) rectangle (2,2);
\draw[muted] (0,0) rectangle (4,2) (0,1)--(4,1) (1,0)--(1,2) (3,0)--(3,2);
\draw[tealink,thick] (2,-.12)--(2,2.12);
\foreach \x/\y in {.5/1.5,.5/.5,2.5/1.5,3.5/.5}
 \node[crossmark] at (\x,\y) {\(\boldsymbol{\times}\)};
\node[left] at (-.15,1.5) {Test \(1\)};
\node[left] at (-.15,.5) {Test \(2\)};
\node[left] at (-.15,-.73) {Crosses};
\node[left] at (-.15,-1.63) {Occupied};
\foreach \x/\a/\b in {.5/2/1,1.5/0/0,2.5/1/1,3.5/1/1}{
 \node at (\x,-.73) {\(\a\)};
 \node at (\x,-1.63) {\(\b\)};}
\draw[muted!65] (4.72,-1.98)--(4.72,3.88);
\node at (9.08,3.65) {\textbf{Answers to the queries}};
\node at (6.12,2.66) {Query};
\node at (9.24,2.66) {Columns \(1,2\)};
\node at (12.25,2.66) {Column \(1\)};
\draw[muted] (5.22,2.18)--(13.45,2.18);
\foreach \y/\name in {1.54/{Test \(1\)},.64/{Test \(2\)},-.26/{Both}}{
 \node at (6.12,\y) {\name};
 \node at (9.24,\y) {\(1\)};
 \node at (12.25,\y) {\(1\)};}
\draw[muted] (5.22,-.78)--(13.45,-.78);
\node at (6.12,-1.52) {Occupied};
\node[tealink] at (9.24,-1.52) {\(1+1-1=1\)};
\node at (12.25,-1.52) {\(1+1-1=1\)};
\end{tikzpicture}
\figcap{\label{foursearch}The two intervals give the same
three answers. Only one of the two shaded columns is
occupied. The second set of answers locates the double
mark in column \(1\), leaving column \(2\) clear.}
\end{diagramfigure}

From the first two answers in Figure~\ref{foursearch}
we know that each row contains one cross in the shaded
half. Between them, the two crosses could occupy both
columns, but the joint count of \(1\) tells us that one
lies directly beneath the other. Since we have counted
the same column twice, once in each row, the number of
occupied columns is \(1+1-1=1\).

Now imagine sliding the right edge of the shaded region
one column to the left and asking the same three
questions again. Notice that all three answers remain
unchanged. We have left out column \(2\) without losing
either cross, so column \(2\) must be clear.

\paragraph{What to subtract when there are many rows.}
With three crosses in one column, subtracting once for
every pair would give \(3-3=0\). We would declare an
occupied column clear. The forest of
Section~\ref{forest} was designed to prevent just this
overcounting. Let \(F_t\) denote its set of edges for
the chosen batch. For an interval \(I\) in the batch,
ask about each row and then about just the pairs joined
by these edges. Call the resulting difference the
\emph{mass} of \(I\),
\begin{equation}\label{mass}
 M(I)=\sum_{i=1}^m |R_{it}\cap I|
     -\sum_{\{i,\ell\}\in F_t}|R_{it}\cap R_{\ell t}\cap I|.
\end{equation}
To read this formula one column at a time, fill in a
dot for each row with a cross in that column and keep
only the edges whose ends are both filled.

\begin{diagramfigure}
\centering
\begin{tikzpicture}[x=1cm,y=1cm]
\foreach \j/\m/\txt in {0/0/{no marks},1/1/{neighbours},2/2/{separated},3/1/{all three}}{
 \begin{scope}[shift={(3.16*\j,0)}]
 \node at (0,1.04) {\txt};
 \draw[muted!60,densely dashed] (-.86,.34)--(.86,.34);
 \ifnum\j=1 \draw[tealink,very thick] (-.86,.34)--(0,.34);\fi
 \ifnum\j=3 \draw[tealink,very thick] (-.86,.34)--(.86,.34);\fi
 \foreach \x in {-.86,0,.86} \draw[muted,fill=white] (\x,.34) circle(.094);
 \ifnum\j>0 \fill[tealink] (-.86,.34) circle(.106);\fi
 \ifodd\j \fill[tealink] (0,.34) circle(.106);\fi
 \ifnum\j>1 \fill[tealink] (.86,.34) circle(.106);\fi
 \node at (0,-.27) {mass \(\m\)};
 \end{scope}}
\end{tikzpicture}
\figcap{\label{masspic}Each drawing uses the same forest on
three rows. Two separated crosses contribute two units
of mass. Adding a cross in the middle row joins the two
components and reduces the mass to one.}
\end{diagramfigure}

Each filled dot contributes one to the first sum
in~\eqref{mass}, and each retained edge subtracts one.
Since the retained graph is a forest, the difference is
the number of connected components among the filled dots.
A clear column contributes zero and every occupied column
contributes at least one. As the separated dots in
Figure~\ref{masspic} show, one occupied column can
contribute \emph{more} than one. Thus \(M(I)\) is an
upper bound on the number of occupied columns in \(I\).

\paragraph{Why the mass is small enough to begin the search.}
We know from the first stage of our search that fewer
than \(h_t\) columns of the chosen batch are occupied.
But as we have just seen, a single occupied column can
contribute more than one unit of mass. How can
we be sure that the total mass is also less than \(h_t\)?

Here, the choice of the forest becomes important.
Each edge \(e\) joins two rows which must have at least
\(w_e\) crosses in common. When we compute the mass
of the whole batch, we subtract at least
\(w_e\) for each such edge. Since the batch contains
\(\sum_i d_{it}+y_t\) crosses in all, and the weights
of the edges add up to \(\sum_i d_{it}-p_t\)
by~\eqref{charge}, we obtain
\[
M(V_t)\le \sum_i d_{it}+y_t-\sum_{e\in F_t}w_e
=p_t+y_t<h_t.
\]
We can now remove all but the first \(h_t\) columns.
Since each column contributes a nonnegative amount,
the mass of the remaining interval is still less
than its length.

We are back in the situation of Section~\ref{halving},
with mass taking the place of the number of occupied
columns. Divide the interval as evenly as possible
and measure the mass of the left half. If it is less
than the length of that half, we continue our search
there. Otherwise the right half must have this property,
since both mass and length add across the two halves.

As we repeat this procedure the interval grows shorter,
while its mass remains strictly less than its length.
By the time we are down to a single column, its mass
must be a nonnegative integer less than one. The only
possibility is zero, so the column is clear.

\subsection{How many queries the search uses}\label{countsearch}
In Figure~\ref{batchsplit} we needed just two questions to
choose a batch. Once we reached the four columns of
Figure~\ref{foursearch}, we asked about each row separately
and then about the two rows together. We did this twice,
first to narrow the search to two columns and then to
choose between them, bringing the total to \(2+3+3=8\)
queries.

With only two rows there was just one pair to ask about.
With ten rows there would be \(45\) pairs, and with \(m\)
rows there are \(\binom{m}{2}=m(m-1)/2\). If we asked
about every pair, doubling the number of rows would
roughly quadruple the number of joint queries at each split.

Here the forest of Section~\ref{forest} serves a second
purpose. We chose its edges to avoid subtracting too much
when several rows rejected the same column. Now those
edges tell us which pairs to ask about. With ten rows
we need at most nine of the \(45\) pairs, bringing the
total, including the ten individual queries, to at most
\(19\) per split. In general, a forest on \(m\) rows has
at most \(m-1\) edges, so even in the second stage each
split takes at most \(2m-1\) queries.

\begin{thm}[Two stages of search]\label{search}
Let \(H\) consist of the first \(h_t\) columns of each
batch \(t\), and let \(x_t=(h_t-p_t)_+\). Suppose that
\(\sum_{u=1}^j x_u>E(j)\) for some \(j\), and let \(s\)
be the number of active batches among the first \(j\),
that is, those with \(x_u>0\).

For any fixed legal table of \(m\) rows, the deterministic
search finds a clear column of \(H\). If it selects batch
\(t\), the total number of interval queries is at most
\begin{equation}\label{queries}
 \underbrace{m\lceil\log_2 s\rceil}
            _{\text{Finding the batch}}
 \;+\;
 \underbrace{(m+|F_t|)\lceil\log_2 h_t\rceil}
            _{\text{Finding the column}}.
\end{equation}
Only edges of \(F_t\) require joint queries.
The search uses \(O(m\log(2|H|))\) queries in all.
\end{thm}
\begin{proof}
By Section~\ref{choosebatch}, the first stage selects a
batch \(t\) in which there are too few extra crosses to
cover all the listed positions. Thus \(p_t+y_t<h_t\),
and Section~\ref{choosecolumn} shows how to find a clear
column among those \(h_t\) positions. It remains to count
the questions asked along the way.

Suppose we begin with eight active batches. The first
split leaves us with four, the second with two and the
third with just one. Three splits still suffice if
we start with seven, since even the larger half contains
only four batches. More generally, if we start with at most \(2^k\) active
batches, where \(k\ge1\), dividing them as evenly as
possible leaves at most \(2^{k-1}\) in either half.
Repeating this argument shows that at most \(k\) splits
are needed to reach a single batch. If we start with
just one, no split is needed.

For \(s\) active batches we therefore take the smallest
nonnegative integer \(k\) for which \(s\le 2^k\), namely
\(\lceil\log_2 s\rceil\). Each split costs one query per
row, since we count the crosses in a single interval
even when it includes inactive batches. This gives the first term of~\eqref{queries}.

Within the chosen batch the same argument gives at most
\(\lceil\log_2 h_t\rceil\) splits. By~\eqref{mass} each
requires \(m\) individual queries and \(|F_t|\) joint
queries, giving the second term. Finally, each active
batch contributes at least one position to \(H\), so
both \(s\) and \(h_t\) are at most \(|H|\). Together
with \(|F_t|\le m-1\), this gives the stated bound.
\end{proof}

For a shortest universal list we may take \(|H|=L\)
in this bound. The restriction to initial intervals costs
us no positions, since permuting the columns within a
batch preserves the promises.

\subsection{From a random choice to a deterministic search}\label{conditional}
Suppose that instead of dividing the four columns of
Figure~\ref{foursearch} into two halves, we simply chose
one of them at random, giving each the same chance of
being chosen. Reading from left to right, the four columns
have masses \(1,0,1,1\), so the average mass we would
obtain, called the \emph{expected mass}, is
\[
                     \frac{1+0+1+1}{4}=\frac34.
\]
Since every occupied column contributes at least one unit
of mass, an average below one tells us that some column
must be clear. How might we use this average to find one?

Imagine that someone has drawn a column at random and
tells us only that it lies in the shaded half.
The two columns in that half are still equally likely,
so our expected mass falls to \((1+0)/2=1/2\). Had we
been told that the column lay in the other half, our
expected mass would have been \((1+1)/2=1\).

Now suppose we are free to choose the half ourselves.
Even without seeing the crosses, we can work out the
average of \(1/2\) from the answers on the right of
Figure~\ref{foursearch}. Since at least one of the two
shaded columns must then be clear, we can confine our
search to this half. A second set of answers tells us
that column \(1\) has mass one, leaving column \(2\) as
the clear column.

\paragraph{Conditional expectation.}
Let \(C\) be a column chosen uniformly from a nonempty
interval \(I\) of listed positions in the selected batch,
and let
\(X=M(\{C\})\) be its mass. Since the masses of the
individual columns add up to \(M(I)\), their average is
\[
                      \mathbb E[X]=\frac{M(I)}{|I|}.
\]
If we learn that \(C\) lies in a nonempty subinterval
\(J\) of \(I\), each of the \(|J|\) remaining columns
now has probability \(1/|J|\). The new average is called
the \emph{conditional expectation} of \(X\) given that
\(C\) lies in \(J\), and we write
\[
 \mathbb E[X\mid C\in J]
   =\frac{1}{|J|}\sum_{c\in J}M(\{c\})
   =\frac{M(J)}{|J|}.
\]

For the full listed interval in the chosen batch,
Section~\ref{choosecolumn} gives \(M(I)<|I|\), so we
start with an average below one. When we split the
interval, each half contributes to this average in
proportion to the number of columns it contains. If
both halves had an average of at least one, the whole
interval would too.

The forest lets us decide which half to keep. We use
the individual and joint counts in~\eqref{mass} to find
the average on the left. If it is below one we keep
that half, and if it is not, we can safely keep the
right half without asking any more questions about this
split. Replacing the random choice of a column by a
sequence of decisions is a form of \emph{derandomization}.
Here we use a threshold version of the \emph{method of
conditional expectations}~\citep{raghavan}.

The average may actually increase from one step to the next. Imagine erasing the two crosses on the right of Figure~\ref{foursearch}.
The average over all four columns is now \(1/4\), yet
we still keep the left half, where it is \(1/2\). What
matters is that the average stays below one until only
a single column remains. Its mass must then be zero.

\subsection{Answering interval queries by integer division}\label{divide}
Theorem~\ref{search} tells us how many questions the search
asks. How much work goes into answering one of them?
If we have to read every entry in a row to count its crosses,
our very first question may take us halfway through the list.
For some tests we can find the answer from the two endpoints
alone.

Suppose, for instance, that we wish to count the multiples
of \(3\) from \(100\) to \(111\), inclusive. Of the \(37\)
positive multiples of \(3\) up to \(111\), the first \(33\)
lie at or below \(99\), leaving four in our interval.
The same subtraction gives the number \(C_d(I)\) of multiples
of any positive integer \(d\) in an interval \(I=[a,b]\)
of positive integers,
\[
 C_d(I)=\left\lfloor\frac{b}{d}\right\rfloor
        -\left\lfloor\frac{a-1}{d}\right\rfloor.
\]

\paragraph{Choosing the list from the counts alone.}
Take a single batch of \(30r\) consecutive positive integers,
where \(r\) is a positive integer. We seek an integer divisible
by none of \(2,3,5\). Label the three rows by these divisors
and put a cross at each multiple. Since every block of \(30\)
consecutive integers contains \(15\) multiples of \(2\),
\(10\) of \(3\) and \(6\) of \(5\), the three rows contain
\(15r,10r,6r\) crosses respectively.

Between them the rows have \(31r\) crosses for just \(30r\)
positions. To see how much room the overlaps leave us,
observe that a multiple of both \(2\) and \(3\) is a multiple
of \(6\), and conversely. Thus rows \(2\) and \(3\) meet
in \(5r\) positions. In the same way, rows \(2\) and \(5\)
share the \(3r\) multiples of \(10\), and rows \(3\) and \(5\)
share the \(2r\) multiples of \(15\).

Suppose we are told only that each row contains at most
the stated number of crosses and each pair shares at least
the stated number of positions. How short a list can we
choose on this information alone?
The forest of Section~\ref{forest} first joins \(2\) to \(3\)
and then \(2\) to \(5\). The remaining edge would close a
triangle. Taking the larger overlap at each row gives the
compulsory counts \((5r,5r,3r)\) in row order \(2,3,5\).
By~\eqref{charge} and~\eqref{spare} the numbers of reserved
places and shared boxes are therefore
\[
 \begin{aligned}
 p&=(5r+5r+3r)-(5r+3r)=5r,\\
 E&=(15r-5r)+(10r-5r)+(6r-3r)=18r.
 \end{aligned}
\]
For one batch, criterion~\eqref{criterion} reduces to
\((h-p)_+>E\), where \(h\) is the length of the list.
Thus any \(5r+18r+1=23r+1\) positions suffice, and the
six bounds alone cannot guarantee a shorter list.

\paragraph{Finding a clear column.}
Once we know which integers the columns represent, we can
answer all five queries in~\eqref{mass} by division. The
two edges of the forest tell us which multiples to subtract,
\[
 M(I)=C_2(I)+C_3(I)+C_5(I)-C_6(I)-C_{10}(I).
\]
Take \(r=1\) and let the batch begin at \(100\). Our list
consists of the first \(24\) integers, from \(100\) to
\(123\). Its left half is the interval we started with,
and the four multiples of \(3\) we counted there give the
second term in
\[
 M([100,111])=6+4+3-2-2=9.
\]

\begin{diagramfigure}
\centering
\begin{tikzpicture}[x=.92cm,y=.61cm]
\fill[warm!11,rounded corners=3pt] (4.57,-.44) rectangle (5.43,3.88);
\foreach \x in {0,...,11}{
 \pgfmathtruncatemacro{\num}{100+\x}
 \node at (\x,3.42) {\(\num\)};
 \draw[muted!42,densely dashed] (\x,2.48)--(\x,.68);
 \foreach \y in {.68,1.58,2.48}
    \draw[fill=white,draw=muted!58] (\x,\y) circle[radius=2.35pt];}
\foreach \y/\d in {2.48/3,1.58/2,.68/5}
  \node[left] at (-.42,\y) {Row \(\d\)};
\foreach \x in {2,8} \draw[tealink,very thick] (\x,2.48)--(\x,1.58);
\foreach \x in {0,10} \draw[tealink,very thick] (\x,1.58)--(\x,.68);
\foreach \x in {2,5,8,11} \fill[tealink] (\x,2.48) circle[radius=3pt];
\foreach \x in {0,2,4,6,8,10} \fill[tealink] (\x,1.58) circle[radius=3pt];
\foreach \x in {0,5,10} \fill[tealink] (\x,.68) circle[radius=3pt];
\draw[muted!65] (-.38,.20)--(11.38,.20);
\node[left] at (-.42,-.18) {Mass};
\foreach \x/\m in {0/1,1/0,2/1,3/0,4/1,5/2,6/1,7/0,8/1,9/0,10/1,11/1}
  \node at (\x,-.18) {\(\m\)};
\end{tikzpicture}
\figcap{\label{dividemass}The left half of the list. The rows
are arranged in the order \(3,2,5\) along the forest.
A filled dot stands for a cross. Each solid line joins two
crosses that count together as one.}
\end{diagramfigure}

Only eight columns in Figure~\ref{dividemass} contain a
cross. Where did the ninth unit of mass come from?
Compare \(102\) with \(105\). Each has two crosses.
At \(102\) a solid line joins them, so we subtract one
when we count the multiples of \(6\). At \(105\) the
two filled dots are separated by an empty one. There is
no edge joining rows \(3\) and \(5\), so both crosses
count towards the mass.

Even allowing for that extra unit, the mass is less than
the length of the interval. The five answers alone therefore
guarantee at least \(12-9=3\) clear columns. We can keep
this half without having to draw the table or discover
where the extra unit arose.

\begin{diagramfigure}
\centering
\begin{tikzpicture}[x=.255cm,y=.56cm]
\foreach \y/\lo/\len/\half/\mass in {4/0/24/12/9,3/0/12/6/5,2/0/6/3/2,1/0/3/1/1,0/1/2/1/0}{
 \draw[fill=muted!7,draw=muted!75] (\lo,\y) rectangle (\lo+\len,\y+.6);
 \ifnum\mass<\half
    \filldraw[draw=tealink,fill=tealink!24] (\lo,\y) rectangle (\lo+\half,\y+.6);
 \else
    \filldraw[draw=tealink,fill=tealink!24] (\lo+\half,\y) rectangle (\lo+\len,\y+.6);
 \fi
 \draw[thick,warm] (\lo+\half,\y-.1)--(\lo+\half,\y+.7);
 \pgfmathtruncatemacro{\aa}{100+\lo}\pgfmathtruncatemacro{\bb}{99+\lo+\len}
 \node[left] at (-.65,\y+.3) {\(\aa\)--\(\bb\)};
 \node at (28,\y+.3) {\(\half\)};
 \node at (35,\y+.3) {\(\mass\)};
 \node at (42,\y+.3) {\ifnum\mass<\half left\else right\fi};}
\node[left] at (-.65,5.42) {Interval};
\node at (12,5.42) {Positions still under consideration};
\node at (28,5.42) {Left size};
\node at (35,5.42) {Left mass};
\node at (42,5.42) {Keep};
\end{tikzpicture}
\figcap{\label{dividepic}The vertical stroke marks the split. Keep the shaded
part. In the fourth row the left part contains just \(100\). Its mass is one,
so the search turns right for the first time. The final position is \(101\).}
\end{diagramfigure}

In each row of Figure~\ref{dividepic} we use two integer
divisions for each of the five counts. These same ten
divisions suffice whether the interval contains a dozen
integers or a million. By Theorem~\ref{search}, answering
all the queries for a list of \(23r+1\) positions thus
takes at most \(10\lceil\log_2(23r+1)\rceil\) divisions.
For these
particular divisors it may well be quicker to test a few
integers in turn.

\section{What an interval can reveal about one hidden pair}\label{separation}
In the preceding section we made use of both individual
and joint queries to find a clear column. How much of an
advantage did we gain by being able to ask about two
rows at once?

Let us return to the eight columns of Figure~\ref{open}
and imagine extending the drawing to \(2k\) columns.
Group neighbouring columns into pairs, which we shall
call \emph{tiles}. The first row marks the left position
of every tile. The second row marks the right position
except in one tile, where it too marks the left.
The right position of this exceptional tile is therefore
the only clear column.

Suppose we are allowed at most \(u\) individual queries
and \(p\) joint queries. We may ask them in any order,
using the answers already obtained to decide what to
ask next. Whatever answers we receive, we must stay
within both allowances. A strategy \emph{distinguishes}
a set \(S\) of tiles if it identifies the exceptional tile
whenever that tile belongs to \(S\). If the query results rule
out every tile in \(S\), we stop and make an arbitrary guess.

\subsection{Reading the endpoints of an interval}
Suppose we ask for the number of crosses in the bottom
row of the shaded interval in Figure~\ref{endpoints}.
When would the answer alone tell us which tile is exceptional?

To see what changes when a tile becomes exceptional,
first put every cross in the bottom row on the right of
its tile. We shall call the resulting count the
\emph{ordinary count}. In the drawing it is four.
We obtain each of the seven possible tables by moving
just one of the bottom crosses one place to the left.
\par\nopagebreak

\begin{diagramfigure}
\centering
\begin{tikzpicture}[x=.75cm,y=.56cm]
\fill[tealink!12] (3,-.12) rectangle (11,2.12);
\foreach \x in {0,2,4,6,8,10,12}{
  \draw[muted,thin] (\x+.06,0) rectangle (\x+1.94,2);
  \draw[muted,thin] (\x+1,0)--(\x+1,2) (\x+.06,1)--(\x+1.94,1);
  \node at (\x+1,2.5) {\(\the\numexpr\x/2+1\relax\)};
  \node[crossmark] at (\x+.5,1.5) {\(\boldsymbol\times\)};
  \node[crossmark] at (\x+1.5,.5) {\(\boldsymbol\times\)};}
\node[left] at (0,2.5) {Tile};
\foreach \x in {3,11}\draw[very thick,tealink] (\x,-.18)--(\x,2.18);
\foreach \x/\delta in {3/-1,7/0,11/+1}{
  \draw[arr,tealink,thick] (\x+.5,-.46)--(\x-.5,-.46);
  \node at (\x,-1.02) {\(\delta\)};}
\draw[tealink] (3,3.03)--(3,3.29)--(11,3.29)--(11,3.03);
\node[fill=white,inner sep=2pt] at (7,3.29) {Queried interval};
\end{tikzpicture}
\figcap{\label{endpoints}The arrows show three alternative
moves. The number beneath each arrow gives the change in
the count for the bottom row if we make that move.}
\end{diagramfigure}

Follow the middle arrow. The cross in tile \(4\) leaves
one shaded square and enters another, so we still count
four. At tile \(2\), however, the cross leaves the shaded
interval, whereas at tile \(6\) it enters. An answer of
three therefore identifies tile \(2\), and an answer of
five identifies tile \(6\).

Imagine stretching the interval until it contains a million
complete tiles. Moving a cross in any one of them still
leaves the count unchanged, as does moving a cross in a
tile wholly outside the interval. Only a tile cut in two
by a boundary can give an answer different from the
ordinary count. There are at most two such tiles,
however long the interval.
A query on the top row always gives the ordinary count.

We can also work backwards from the two tiles we wish
to test. For \(a<b\), start the interval at the right
position of tile \(a\) and end it at the left position
of tile \(b\), including both positions. In the ordinary
pattern the bottom crosses we count belong to tiles
\(a,a+1,\ldots,b-1\). If \(j\) denotes the exceptional
tile, the answer is therefore
\[
 \begin{cases}
    b-a-1 & \text{if } j=a,\\
    b-a+1 & \text{if } j=b,\\
    b-a   & \text{otherwise}.
 \end{cases}
\]
Even the ordinary answer can identify the tile. If we
have already narrowed the possibilities in
Figure~\ref{endpoints} to \(2,4,6\), an answer of four
rules out both endpoints and leaves only tile \(4\).

\paragraph{How the two kinds of query work together.}
With two individual queries we can distinguish five
possible tiles. Test two of them as above. Unless the
answer identifies one of the two, it leaves three,
which one more query can distinguish. With \(u\) individual queries we can test \(u\) pairs
of tiles. If all \(u\) answers are ordinary, we have
eliminated \(2u\) possibilities. This is why we can
start with \(2u+1\).

Suppose now that we may ask one joint question before
our two individual ones. Since the only double mark is in the
left position of the exceptional tile, a joint query on
a block of whole tiles tells us whether the exceptional
tile lies in that block. We can therefore start with ten
possibilities and ask about the first five. Whichever
answer we receive, we are back to five possibilities.
With two joint queries we can start with twenty,
narrowing the choice first to ten tiles and then to five.

Each joint query we place before the individual ones
thus doubles the number of possibilities we can handle.
It remains to show that no other order of asking the
questions can improve on this count.

\begin{thm}[Two query budgets]\label{gap}
Let \(k\ge1\) and \(u,p\ge0\) be integers, and let
\(S\subseteq\{1,\ldots,k\}\) be a prescribed set of tiles.
A deterministic strategy using at most \(u\) individual
queries and at most \(p\) joint queries for every sequence of
query results can distinguish \(S\) if and only if
\[
                  |S|\le C(u,p),\qquad C(u,p)=(2u+1)2^p.
\]
To identify the exceptional tile among all \(k\) tiles
requires exactly \(\lfloor k/2\rfloor\) queries if only
individual queries are allowed, or \(\lceil\log_2 k\rceil\)
if only joint queries are allowed.
\end{thm}
\begin{proof}
Suppose we try the same strategy on each of the \(k\)
possible tables in turn. We count one success whenever
the strategy identifies the exceptional tile. To
distinguish \(S\) it must succeed on every tile in \(S\),
but it may make mistakes elsewhere.

Let \(P(n)\) be the assertion that for every pair of
budgets with \(u+p=n\), every deterministic strategy
respecting those budgets is correct on at most \(C(u,p)\)
tiles, for any \(k\ge1\).

\emph{Base case.} When \(n=0\), the strategy must name
a tile without receiving any information. Its answer
is the same on every input and can be correct for at
most one tile. Since \(C(0,0)=1\), this proves \(P(0)\).

\emph{Inductive step.} Assume \(P(n)\) and let
\(u+p=n+1\). A strategy that stops immediately is correct
on at most one tile, and \(C(u,p)\ge1\). Otherwise we
consider its first query.

\emph{Case 1. The first query is joint.}
There is just one double mark, so even if the interval
cuts through a tile the only possible answers are zero
and one. Each answer leaves a strategy with budgets
\(u,p-1\). By \(P(n)\) it can be correct on at most
\(C(u,p-1)\) tiles. The two sets of inputs giving these
answers are disjoint, so the total number of successes
is at most
\[
              2C(u,p-1)=2(2u+1)2^{p-1}=C(u,p).
\]

\emph{Case 2. The first query is individual.}
Set aside the tiles that give an answer different from
the ordinary count. As Figure~\ref{endpoints} shows,
there are at most two. All the other tiles give the same
answer and hence lead to the same remaining strategy.
Its budgets are \(u-1,p\), so by \(P(n)\) it can succeed
on at most \(C(u-1,p)\) of these tiles. Even if the
strategy also succeeds on both tiles set aside, the
total is at most \(C(u-1,p)+2\). Since \(2^p\ge1\),
we have \(2\le 2\cdot 2^p\), and hence
\[
 \begin{aligned}
 C(u-1,p)+2
   &=(2u-1)2^p+2\\
   &\le (2u-1)2^p+2\cdot 2^p\\
   &=(2u+1)2^p\\
   &=C(u,p).
 \end{aligned}
\]
When \(p>0\), the inequality is strict. In fact, the
bound in Case~2 falls short of \(C(u,p)\) by
\(2\cdot 2^p-2=2(2^p-1)\).

In either case the strategy succeeds on at most
\(C(u,p)\) tiles. This proves \(P(n+1)\) and completes
the induction.

\emph{Attaining the bound.}
Suppose \(|S|\le C(u,p)\). Arrange the tiles of \(S\)
in their original order. If more than \(2u+1\)
possibilities remain, split them into two groups as
evenly as possible. Ask for the joint count from the
beginning of the table to the end of the last tile in
the first group. The interval may contain tiles outside
\(S\), but among the possibilities still under
consideration it contains exactly the first group.

Since \(C(u,p)=2C(u,p-1)\) for \(p>0\), either answer
leaves at most \(C(u,p-1)\) possibilities. Repeating the
split whenever necessary brings us down to at most
\(C(u,0)=2u+1\) possibilities in at most \(p\) joint
queries. While two or more tiles remain, choose any two and use
them as the endpoints of a bottom row query as above.
We either identify the exceptional tile or eliminate
both. After at most \(u\) such queries we have our answer,
since a single remaining tile requires no further query.
If \(S\) was empty to begin with, any guess suffices.

For the full search, set \(|S|=k\). With \(p=0\) we
seek the least integer \(u\) for which \(2u+1\ge k\),
namely \(\lfloor k/2\rfloor\). With \(u=0\) the least
integer \(p\) for which \(2^p\ge k\) is
\(\lceil\log_2 k\rceil\).
\end{proof}

The difference in Case~2 explains why the order matters.
With two queries of each kind we can distinguish twenty
tiles, but if we ask an individual question first, we
can distinguish at most \(C(1,2)+2=14\). In general, whenever
both kinds of query are available, we must begin with a
joint query to distinguish all \(C(u,p)\) possibilities.
For a smaller set of tiles we may have more freedom.

\paragraph{Giving every tile the same chance.}
Return to the seven tiles of Figure~\ref{endpoints}, and
suppose we have two individual queries and no joint ones.
We can distinguish any five tiles we please. If we always
choose the same five, however, someone who knows our
strategy can put the exceptional tile in one of the two
places where we fail.

Instead, write the seven tile numbers around a circle.
Choose a starting number at random, giving each number
the same chance, and take five numbers clockwise,
including the one we started from.

\begin{diagramfigure}
\centering
\begin{tikzpicture}[x=1cm,y=1cm]
\begin{scope}[shift={(2.32,0)}]
  \draw[muted!45] (0,0) circle (1.68);
  \draw[tealink!23,line width=10pt,line cap=round]
    ({90+720/7}:1.68) arc[start angle={90+720/7},end angle={90-720/7},radius=1.68];
  \foreach \k in {1,...,7}{
    \pgfmathsetmacro{\ang}{90-360*(\k-1)/7}
    \ifnum\k=4\def\clr{muted}\else
      \ifnum\k=5\def\clr{muted}\else\def\clr{tealink}\fi\fi
    \node[circle,draw=\clr,fill=white,text=\clr,minimum size=.57cm,inner sep=0pt]
      at (\ang:1.68) {\(\k\)};}
  \draw[arr,tealink] ({90+720/7}:1.10)
    arc[start angle={90+720/7},end angle={90-720/7},radius=1.10];
  \node at (0,0) {Start at \(6\)};
\end{scope}
\begin{scope}[shift={(7.40,0)},x=.59cm,y=.51cm]
  \node at (3,4.85) {Tile};
  \node[left] at (-1.1,3.95) {Start};
  \fill[tealink!13] (-.48,-3.48) rectangle (.48,3.48);
  \draw[warm,rounded corners=2pt] (-1.48,-2.45) rectangle (6.48,-1.55);
  \foreach \i in {0,...,6}{
    \node at (\i,3.95) {\(\the\numexpr\i+1\relax\)};
    \node at (-1,{3-\i}) {\(\the\numexpr\i+1\relax\)};
    \foreach \j in {0,...,6}{
      \pgfmathtruncatemacro{\dist}{mod(\j-\i+7,7)}
      \ifnum\dist<5
        \fill[tealink] (\j,{3-\i}) circle[radius=2.55pt];
      \else
        \draw[muted!55] (\j,{3-\i}) circle[radius=2.15pt];
      \fi}}
\end{scope}
\end{tikzpicture}
\figcap{\label{cyclicfive}Starting at \(6\) selects
\(6,7,1,2,3\), as the outlined row shows. A filled dot
means the tile is selected. Read down the shaded column
to find the five starts that include tile \(1\).}
\end{diagramfigure}

The circle serves only to choose the tiles. For the
outlined row of Figure~\ref{cyclicfive} we return to
the original order \(1,2,3,6,7\) and test \(1,2\)
together, then \(3,6\) if necessary. The second interval
passes through tiles \(4\) and \(5\), but neither can
alter its count. Two ordinary answers leave tile \(7\).

Read across any row of the array and we see five tiles
on which the search succeeds. Reading down the column
for tile \(1\), for instance, we see that the starts
\(1,4,5,6,7\) all include it. Every column contains
five filled dots, so the probability of success is
\(5/7\) wherever the exceptional tile lies. The same
two readings give the general result.

\begin{cor}[Randomized search]\label{random}
Let \(k\ge1\). Suppose the budgets \(u,p\) must hold for
every outcome of the random choices and every sequence of
query results. The largest success probability we can guarantee
for every exceptional tile is
\[
             \frac{c}{k},\qquad c=\min\{k,C(u,p)\}.
\]
\end{cor}
\begin{proof}
\emph{Reading across the rows.}
Fix all the random choices in advance, so that the
strategy is now deterministic. Just as in one row of
Figure~\ref{cyclicfive}, put a dot beneath each tile
for which this strategy succeeds. By Theorem~\ref{gap}
there are at most \(c\) dots in the row. Thus the
expected number of dots in a randomly chosen row is
at most \(c\), however the choices are distributed.

\emph{Reading down the columns.}
Let \(P_j\) be the probability of success when tile \(j\)
is exceptional. Column \(j\) contributes one to the
row count with probability \(P_j\) and zero otherwise,
so its expected contribution is \(P_j\). Adding these
contributions gives the expected number of dots in
the row. Hence
\[
                  \sum_{j=1}^k P_j\le c.
\]
If every \(P_j\) exceeded \(c/k\), their sum would exceed
\(c\). Thus no strategy can guarantee more than \(c/k\).

To attain this probability, choose a starting tile
uniformly on the circle and take \(c\) consecutive tiles,
as in Figure~\ref{cyclicfive}. A given tile is included
if we start there or at any of the \(c-1\) tiles
immediately preceding it. These are \(c\) distinct choices
among \(k\). In the original order, apply
Theorem~\ref{gap} to the selected set, always returning
a tile in that set. We succeed exactly when the exceptional
tile was included, with probability \(c/k\).
\end{proof}

\subsection{How much is a second round worth?}\label{rounds}
With two individual queries and two joint queries we
could distinguish twenty tiles. How much did we gain
by waiting for the joint counts before choosing the
intervals for the individual queries?

We call a set of queries submitted together a \emph{round}.
We receive all the answers from one round before choosing
the queries for the next. Let us compare what we can do
in one round with what we can do in two.

\paragraph{Four queries in one round.}
Our first joint query covers tiles \(1\) to \(10\) and
our second covers tiles \(6\) to \(15\). Each counts the
columns in its interval in which both rows have a cross.

Suppose tile \(12\) is the exceptional tile. Its two
columns are \(23\) and \(24\). Both rows mark column \(23\),
leaving column \(24\) clear. Since column \(23\) lies only
in the second interval, the first count is \(0\) and the
second is \(1\). We write the two counts side by side as
\(01\). If tile \(7\) were exceptional instead, its left
column would lie in both intervals, giving \(11\).
The four possible pairs of query results divide the
twenty tiles into four groups of five.

\begin{diagramfigure}
\centering
\begin{tikzpicture}[x=.62cm,y=.62cm]
\tikzset{jointbar/.style={tealink,line width=1.35pt},
 probe/.style={warm,line width=1.1pt},
 tip/.style={circle,fill=warm,inner sep=0pt,minimum size=4.5pt}}
\foreach \y/\titletext in {0/{One round},-5.6/{Two rounds with joint query results \(01\)}}{
 \begin{scope}[shift={(0,\y)}]
 \node[anchor=west,inner sep=0pt] at (0,3.02) {\textbf{\titletext}};
 \ifdim\y pt<0pt
   \fill[tealink!12] (10,-.19) rectangle (15,1.81);
 \fi
 \foreach \i in {0,...,19}{
   \draw[muted!65] (\i,0) rectangle ++(1,.84);
   \node at (\i+.5,.42) {\(\the\numexpr\i+1\relax\)};}
 \foreach \i/\a in {0/10,5/11,10/01,15/00}{
   \node[tealink] at (\i+2.5,1.34) {\(\a\)};
   \draw[tealink,thick] (\i,0) rectangle ++(5,.84);}
 \draw[jointbar] (0,2.46)--(10,2.46) node[right,text=black]{first joint query};
 \draw[jointbar] (5,1.92)--(15,1.92) node[right,text=black]{second};
 \ifdim\y pt<0pt
   \foreach \x in {10.5,12.5}
     \draw[probe] (\x,-.55) node[tip]{}--++(1,0) node[tip]{};
   \draw[muted] (14.5,-.03)--(14.5,-1.0)
     node[below left,text=black]{\(15\) remains if both counts are ordinary};
 \else
   \foreach \x in {.5,10.5}
     \draw[probe] (\x,-.55) node[tip]{}--++(5,0) node[tip]{};
   \node at (10,-1.25) {Four endpoints fixed before either joint answer is known};
 \fi
 \end{scope}}
\end{tikzpicture}
\figcap{\label{twenty}Each square represents one tile.
The dots below the squares mark the two ends of each
bottom row query. Above, one endpoint falls in each group.
Below, we can put all four in the group selected by \(01\).}
\end{diagramfigure}

In the upper drawing of Figure~\ref{twenty} our first
bottom row interval runs from the right position of tile
\(1\) to the left position of tile \(6\). The second tests
\(11\) and \(16\) in the same way. If either count differs
from its ordinary value, we know which of these four
tiles is exceptional. Otherwise the joint answers tell
us the group, but within that group the four remaining
tiles all give the same answers. We can be right on at
most one of the four.

For instance, if the joint query results are \(01\) and
both individual counts are ordinary, we can rule out
tile \(11\), leaving \(12,13,14,15\).
Let us agree to choose the first remaining tile, here
\(12\). Applying the same rule in each group lets us
distinguish the eight tiles
\[
              \{1,2,\ 6,7,\ 11,12,\ 16,17\}.
\]
No other placement can improve on eight. At most four
tiles can change either individual count, and for all
the others we have only the four possible pairs of joint
answers to tell them apart.

\paragraph{Four queries in two rounds.}
Keep the joint intervals where they are, but wait for
the joint query results before placing the two bottom row
intervals. If the results are \(01\), slide the four endpoints
into the third group as in the lower drawing. We now test \(11,12\)
and \(13,14\) simultaneously. Two ordinary counts leave
only \(15\). We can do the same in whichever group the
first round selects.

In the upper drawing each group has just one endpoint
of its own. In the lower drawing any group can have all
four, since we shall search only the one the joint
answers select. By waiting once we have raised the
number of distinguishable tiles from eight to twenty.

\paragraph{How many groups can joint queries distinguish?}
Our two joint queries gave all four possible pairs of
zeros and ones. With three joint queries we might therefore
expect eight patterns. To see what prevents this,
follow the three intervals in Figure~\ref{sixresults} from
left to right, imagining that the exceptional tile moves
with you.

\begin{diagramfigure}
\centering
\begin{tikzpicture}[x=1.65cm,y=.62cm]
 \foreach \i in {0,...,6}
   \draw[muted!45,densely dashed] (\i,.05)--(\i,3.05);
 \foreach \i/\y in {0/2.66,1/1.91,2/1.16}{
   \node[left] at (-.12,\y) {Query \(\the\numexpr\i+1\relax\)};
   \draw[tealink,thick] (\i,\y) -- ++(3,0);
   \foreach \x in {\i,\i+3}
      \fill[tealink] (\x,\y) circle[radius=2.45pt];}
 \foreach \x/\s in {0/100,1/110,2/111,3/011,4/001,5/000}{
   \node at (\x+.5,.44) {\(\s\)};
   \node at (\x+.5,-.43) {\(\the\numexpr\x+1\relax\)};}
 \node[left] at (-.12,.44) {Query results};
 \node[left] at (-.12,-.43) {Group};
\end{tikzpicture}
\figcap{\label{sixresults}Each interval covers three
consecutive groups. Passing the left end of an interval
changes its answer from zero to one, and passing the
right end changes it back.}
\end{diagramfigure}

As we enter the first group, only the first interval
contains us, giving \(100\). By the third group all
three answers are one. We then leave the intervals in
the order in which we entered them, until in the sixth
group we are outside all three. We have crossed six
endpoints and seen six different patterns.

Could we obtain a seventh by placing the intervals
differently? Begin the count just to the left of the
table, where all answers are zero, and finish just to
its right. Each of \(b\) intervals gives us at most two
changes. Even if all \(2b\) changes occur separately,
the last brings us back to the pattern we started with.
Thus for \(b>0\) we can see at most \(2b\) distinct
patterns. This argument also covers intervals that cut
through tiles, since the only column marked by both
rows is the left column of the exceptional tile, and
these left columns occur in order.

With no joint queries all the tiles belong to one group.
An upper bound on the number of distinct patterns of
query results is therefore
\[
 f(0)=1,\qquad f(b)=2b\quad(b\ge1).
\]
For \(b\ge1\) and at least \(2b\) possible tiles, divide
them in their original order into \(2b\) consecutive groups. Let
the first interval cover groups \(1\) through \(b\), the
second groups \(2\) through \(b+1\), and in general let
interval \(i\) cover groups \(i\) through \(i+b-1\).
As in Figure~\ref{sixresults}, the answers turn to one
in order and then return to zero in the same order.
The first \(b\) patterns all begin with one and the last
\(b\) with zero. Within each half the number of ones
changes at each step, so all the patterns are distinct.

If fewer groups are needed, leave the last groups empty
and omit any query that would always return zero. Gaps
between possible tiles cause no difficulty, since we can
span them with one interval. Thus on \(k\) possible tiles
the maximum number of patterns is \(\min\{k,f(b)\}\).

\paragraph{Saving the individual queries for the last round.}
Think again of the four endpoints in Figure~\ref{twenty}.
If we place the endpoints before seeing the joint query
results, the same four endpoints must serve all four groups.
By waiting, we can choose a different placement for each
pair of query results. We use only one of these placements,
so the number of queries stays the same.

We shall find the largest number of tiles we can distinguish
in at most \(r\) rounds with \(u\) individual and \(p\) joint
queries, allowing the table to be as long as we wish. A \emph{schedule} \((b_1,\ldots,b_r)\)
lists the nonnegative numbers of joint queries allowed
in the successive rounds.
Even with a fixed schedule, we can use earlier query
results to choose the intervals for the next round.
A general strategy can also use those results to decide
how many queries of each kind to make. We shall see that
a fixed schedule can
do just as well, with all the individual queries saved
for the last round.

To read the formula below, start with the last round.
Its joint queries can distinguish \(f(b_r)\) groups,
and the endpoints of the individual queries let us
test another \(2u\) tiles. If there is a preceding round,
each of its \(f(b_{r-1})\) possible patterns of query
results can lead to a search of this size. Working back to the
first round in this way explains why the earlier
factors multiply.

\begin{thm}[Search in rounds]\label{roundcapacity}
Let \(r\ge1\) and \(u,p\ge0\) be integers.
A deterministic strategy can distinguish a prescribed
set \(S\) of tiles in at most \(r\) rounds, using at most
\(u\) individual and \(p\) joint queries for every sequence
of query results, if and only if \(|S|\le C_r(u,p)\), where
\begin{equation}\label{roundeq}
 C_r(u,p)=
 \max_{\substack{b_1+\cdots+b_r\le p\\ b_i\ge0}}
 \left(\prod_{i=1}^{r-1} f(b_i)\right)\bigl(f(b_r)+2u\bigr).
\end{equation}
The maximum is over integer schedules. For \(r=1\) the
empty product is \(1\). On \(k\ge1\)
tiles the best success probability that a randomized
strategy can guarantee under the same budgets is
\(\min\{1,C_r(u,p)/k\}\).
\end{thm}

\begin{proof}
We first consider deterministic searches. As in the proof
of Theorem~\ref{gap}, we try the same strategy with each
tile in turn as the exceptional tile and count how often
it succeeds.

Let \(C_r(u,p)\) denote the maximum in~\eqref{roundeq}.
For \(r\ge1\), let \(P(r)\) assert that both statements
below hold for all budgets \(u,p\).
\begin{enumerate}
\item In at most \(r\) rounds, no deterministic strategy
within these budgets can succeed on more than \(C_r(u,p)\)
tiles.
\item There is a single schedule of \(r\) rounds under
which we can distinguish any prescribed set \(S\) of at
most \(C_r(u,p)\) tiles, saving all individual queries
for the last round.
\end{enumerate}
Only the number of joint queries allowed in each round
is fixed by the schedule. We may choose the intervals
to suit \(S\) and the query results so far. We allow unused
queries and empty rounds. For \(S=\varnothing\) any guess
suffices, so we may assume \(S\ne\varnothing\).

We prove the two statements together by induction on \(r\).

\emph{Base case.}
We first prove \(P(1)\). With only one round we must
choose all the intervals before seeing any query results.
Mark the endpoints of the individual queries on the table. As
Figure~\ref{endpoints} shows, moving the bottom cross
in a tile changes a count only when the cross passes
an endpoint. Set aside the tiles cut by these endpoints.
There are at most two per query, hence at most \(2u\)
in all.

On the remaining tiles the individual counts are all
ordinary, so only the joint query results can tell these
tiles apart. They form at most \(f(p)\) distinct patterns.
For each pattern the strategy must name the same tile
every time, so it can be right on at most one tile per
pattern. Including the tiles set aside, we
obtain the upper bound \(2u+f(p)=C_1(u,p)\).

To prove the second assertion, take any set \(S\) with
\(|S|\le f(p)+2u\). Set aside pairs of tiles from
\(S\) until at most \(f(p)\) tiles remain. Since \(f(p)\ge1\),
there are at least two tiles to choose from whenever
another pair is needed. After \(u\) pairs we would
have removed \(2u\) tiles, so we must stop by then.

For each pair, query the bottom row from the right column
of the earlier tile to the left column of the later one.
A count one below the ordinary value identifies the earlier
tile, while a count one above it identifies the later one.
For the remaining tiles choose the joint intervals as in
Figure~\ref{sixresults}, with one tile per group. All
these intervals can be chosen in advance. If every
individual count is ordinary, we can rule out all the
pairs and identify the exceptional tile from the joint
query results. This proves \(P(1)\).

\emph{Inductive step.}
Suppose \(P(r)\) holds for some \(r\ge1\) and all
budgets. To prove \(P(r+1)\), consider the first round
of an arbitrary strategy. Once we know the query results
from this round, we have a search with at most \(r\) rounds left.

If we use \(a\) individual and \(b\) joint queries in
the first round, at most \(2a\) tiles can change an
individual count. Set these tiles aside and group the
rest by their joint query results. There are at most \(f(b)\)
such groups.

The strategy can choose a different search for each
group, but each search has the same remaining budgets
\(u-a\) and \(p-b\). By the first assertion of \(P(r)\)
it can succeed on at most \(C_r(u-a,p-b)\) tiles in its
group. Even if we succeed on every tile set aside, the
total number of successes is at most
\[
                  2a+f(b)C_r(u-a,p-b).
\]

To compare this bound with \(C_{r+1}(u,p)\), consider
what we gain by saving the \(a\) individual queries
for the last round. In Figure~\ref{twenty}, a bottom
row query chosen in advance could test just two tiles
out of twenty. If we wait for the joint query results,
we can use that same query to test tiles \(11\) and \(12\)
when the results are \(01\), or tiles \(16\) and \(17\)
when they are \(00\).
Only one group survives, so we can make a different
choice of endpoints for each group at the cost of a
single query.

To measure this advantage, take a schedule attaining
\(C_r(u-a,p-b)\) and allow \(a\) more individual queries
in its last round. In~\eqref{roundeq} the last factor
increases by \(2a\). Since every earlier factor is at
least one, the value of the schedule increases by at
least \(2a\). Thus
\[
 C_r(u,p-b)\ge C_r(u-a,p-b)+2a.
\]
In the first round the \(a\) individual queries could
single out at most \(2a\) tiles across the whole table.
The increase just found applies within each of the \(f(b)\)
possible groups. Since \(f(b)\ge1\),
\[
 \begin{aligned}
 2a+f(b)C_r(u-a,p-b)
 &\le f(b)\bigl(C_r(u-a,p-b)+2a\bigr)\\
 &\le f(b)C_r(u,p-b)\\
 &\le C_{r+1}(u,p).
 \end{aligned}
\]
The last inequality follows because we can begin a
schedule with \(b\) joint queries and follow it with
an optimal schedule for the remaining \(r\) rounds.
This proves the first assertion of \(P(r+1)\).

To prove the second assertion, let \(b\) be the first
entry of a maximizing schedule for \(r+1\) rounds.
The remaining \(r\) entries must maximize the product
for the remaining budgets, since otherwise we could
improve the schedule by replacing them. Thus
\[
             C_{r+1}(u,p)=f(b)C_r(u,p-b).
\]
Given any set \(S\) of at most this size, read its tiles
from left to right and divide them into at most \(f(b)\)
groups of at most \(C_r(u,p-b)\) tiles each. Use the
\(b\) joint queries of the first round to identify the
group containing the exceptional tile.

Now apply the second assertion of \(P(r)\) with budgets
\(u\) and \(p-b\). It gives us a single schedule for the
remaining \(r\) rounds that works whichever group the
first round selects. All individual queries still come
in the last round. Placing the \(b\) joint queries before
this schedule proves the second assertion of \(P(r+1)\).

\begin{samepage}
We have proved \(P(1)\) and shown that \(P(r)\) implies
\(P(r+1)\). By induction, both assertions hold for
every \(r\ge1\). In particular, a strategy distinguishing
\(S\) must succeed on all \(|S|\) of its tiles, so the
first assertion gives \(|S|\le C_r(u,p)\). Conversely,
whenever \(|S|\le C_r(u,p)\), the second assertion
provides a strategy distinguishing \(S\). This proves
the stated equivalence.\par
\end{samepage}

\emph{Randomized search.}
Let \(c=\min\{k,C_r(u,p)\}\). Once we fix the random
choices, the resulting deterministic strategy is correct
on at most \(c\) tiles. As in Corollary~\ref{random},
each tile contributes one to this count when the search
succeeds on it and zero otherwise. Its average contribution
is therefore its probability of success. Adding over the
\(k\) tiles, we find that the sum of these probabilities
is at most \(c\), so at least one of them is at most
\(c/k\).

To attain this guarantee, arrange the \(k\) tiles on a
circle as in Figure~\ref{cyclicfive}. Choose a starting
tile uniformly at random and take \(c\) consecutive tiles,
including the starting tile. The exceptional tile is
included if we start there or at any of the \(c-1\)
tiles just before it, giving \(c\) possible starts out
of \(k\). By the second part of \(P(r)\) we can distinguish
the selected tiles in their original linear order.

Thus our strategy succeeds with probability at least
\(c/k\) on every tile, while every strategy succeeds
with probability at most \(c/k\) on some tile. The
largest probability of success we can guarantee is
therefore
\begin{equation*}
  \frac{c}{k}=\frac{\min\{k,C_r(u,p)\}}{k}
             =\min\left\{1,\frac{C_r(u,p)}{k}\right\}.
  \qedhere
\end{equation*}
\end{proof}

\paragraph{Choosing a schedule.}
Return to our twenty tiles. We have two joint queries,
and we may spend zero, one or both in the first round.
The two individual queries can wait until the second.
Reading the table across, multiply the number of groups
we can distinguish in the first round by the number of
tiles we can distinguish within any one of them in the
second.
\[
 \begin{array}{ccccc}
 \multicolumn{2}{c}{\text{Joint queries}}&
 \text{Groups}&\text{Tiles per group}&\text{Total}\\
 \text{Round 1}&\text{Round 2}& f(b_1)& f(b_2)+4&
    f(b_1)(f(b_2)+4)\\ \hline
 0&2&1&8&8\\
 1&1&2&6&12\\
 2&0&4&5&20
 \end{array}
\]
The first row puts all four queries in the second round,
so it is the one-round search with an empty round in
front. The last row gives the strategy in
Figure~\ref{twenty}.

In making this table we have used the whole joint
allowance. We may always do so, since adding an unused
query to the last round cannot decrease \(f(b_r)\).

With more rounds we can make the same comparison without
listing every schedule. If we spend \(b\) joint queries
first, the best remaining capacity is already given by
the entry for \(r-1\) rounds and \(p-b\) joint queries.
Thus for fixed \(u\) we can fill a table one row at a
time by \emph{dynamic programming},
\[
 C_1(u,p)=f(p)+2u,\qquad
 C_r(u,p)=\max_{0\le b\le p} f(b)\,C_{r-1}(u,p-b)
 \quad(r\ge2).
\]
There are \(p+1\) entries in each row, one for each
budget from zero to \(p\), and at most \(p+1\) choices
to compare in each entry. Filling \(r\) rows therefore
takes \(O(r(p+1)^2)\) arithmetic operations. If we record
a maximizing \(b\) in each entry, we can recover a
schedule by following these choices back through the
table.

\section{Searching two rows without the pair pattern}\label{arbitrary}
In Section~\ref{separation}, once we found the column
marked by both rows, we knew where to look for the clear
column. It was the next one to the right. How much harder
does the search become when the two columns can be anywhere
in the table?

Start with a cross in the top row of each odd column and
one in the bottom row of each even column. In the bottom
row move the cross from column \(2\) to column \(1\), as
on the left of Figure~\ref{farapart}. This gives the
familiar exceptional tile. Now put that cross back and
move the cross from column \(8\) to column \(1\) instead.

\begin{diagramfigure}
\centering
\begin{tikzpicture}[x=.68cm,y=.68cm]
\foreach \z/\last in {0/2,10.3/8}{
 \begin{scope}[shift={(\z,0)}]
 \node at (4,3.35) {\textbf{Move the cross from \(\last\) to \(1\)}};
 \fill[warm!12] (0,0) rectangle (1,2);
 \fill[tealink!13] (\last-1,0) rectangle (\last,2);
 \foreach \j in {1,...,8}{
   \node at (\j-.5,2.46) {\(\j\)};
   \ifodd\j
    \node[crossmark] at (\j-.5,1.5) {\(\boldsymbol{\times}\)};
   \else
    \ifnum\j=\last\relax\else
     \node[crossmark] at (\j-.5,.5) {\(\boldsymbol{\times}\)};
    \fi
   \fi}
 \node[crossmark] at (.5,.5) {\(\boldsymbol{\times}\)};
 \draw[muted] (0,0) rectangle (8,2) (0,1)--(8,1);
 \foreach \j in {1,...,7}\draw[muted] (\j,0)--(\j,2);
 \draw[tealink,thick] (\last-1,0) rectangle (\last,2);
 \draw[arr,warm,thick] (\last-.5,-.07) .. controls
   (\last-.5,-1.15) and (.5,-1.15) .. (.5,-.07);
 \node at (4,-1.40) {Column \(\last\) is clear};
 \end{scope}}
\end{tikzpicture}
\figcap{\label{farapart}The bottom cross in column \(1\)
has come from a different place in each drawing. Every
joint query gives the same answer in the two drawings,
even though they have no clear column in common.}
\end{diagramfigure}

Choose any interval and ask how many of its columns
contain two crosses. In either drawing the answer is
one if the interval contains column \(1\) and zero
otherwise. Even if we knew the answers for \emph{every}
interval, we could never tell from the joint counts
alone whether to choose column \(2\) or column \(8\).

We now allow any arrangement of crosses on \(2k\)
columns subject to two conditions. Each of the two
rows contains at most \(k\) crosses, and at least one
column contains a cross in both rows. Together the
rows have at most \(2k\) crosses. Since two of these
crosses fall in the same column, at most \(2k-1\)
columns are occupied. At least one must be clear.

\paragraph{Counting the clear columns in an interval.}
Look at the first four columns of the drawing on the
right. The top row contains two crosses and the bottom
row three. If we subtracted both counts from four, we
would be left with \(4-2-3=-1\) clear columns. We can
see where the extra subtraction occurred. Having already
removed column \(1\) on account of its top cross, we
removed it again on account of its bottom cross.

For an interval \(I\), let \(A\) and \(B\) be the
numbers of crosses in the top and bottom rows, and
let \(J\) count the columns in which both rows have
a cross. Each of these \(J\) columns has been subtracted
twice. Adding it back once gives
\[
 \text{number of clear columns in }I=|I|-A-B+J.
\]
Thus with two individual queries and one joint query we
can count the clear columns without knowing where any
of the crosses lie.

Suppose we are allowed just one joint query. If we use
it on the first four columns in our example, the three
counts give \(4-2-3+1=0\). We can therefore pass over
all four columns and spend the rest of our search on
columns \(5\) to \(8\).

\begin{diagramfigure}
\centering
\begin{tikzpicture}[x=.88cm,y=.64cm]
 \node at (2,4.63) {\textbf{Count the left half}};
 \node at (10.8,4.63) {\textbf{Search the right half}};
 \fill[warm!10] (0,.86) rectangle (1,3.53);
 \foreach \i in {1,...,4}{
   \node at (\i-.5,3.95) {\(\i\)};
   \node at (\i-.5,3.20) {\(1\)};
   \node at (\i-.5,.42) {\(0\)};
   \node at (8.3+\i,3.95) {\(\the\numexpr\i+4\relax\)};}
 \foreach \y/\txt in {3.20/{Start},2.54/{Top},1.88/{Bottom},1.22/{Both},.42/{Clear}}
   \node[left] at (-.16,\y) {\txt};
 \foreach \x/\y in {.5/2.54,2.5/2.54,.5/1.88,1.5/1.88,3.5/1.88}
   \node at (\x,\y) {\(-1\)};
 \node[warm] at (.5,1.22) {\(\boldsymbol{+1}\)};
 \foreach \y/\txt in {3.20/{4},2.54/{-2},1.88/{-3},1.22/{+1},.42/{0}}
   \node at (4.82,\y) {\(\txt\)};
 \node at (4.82,3.95) {Sum};
 \draw[muted] (0,3.55)--(5.45,3.55) (0,.85)--(5.45,.85)
    (4.08,3.55)--(4.08,.1);
 \draw[arr,thick,tealink] (5.74,1.96)--(8.35,1.96)
    node[midway,above,text=black]{Keep \(5\)--\(8\)};
 \fill[tealink!12] (11.8,1.15) rectangle (12.8,3.55);
 \draw[muted] (8.8,1.15) rectangle (12.8,3.55)
   (8.8,2.35)--(11.8,2.35);
 \foreach \x in {9.8,10.8,11.8}\draw[muted] (\x,1.15)--(\x,3.55);
 \foreach \x/\y in {9.3/2.95,10.3/1.75,11.3/2.95}
   \node[crossmark] at (\x,\y) {\(\boldsymbol{\times}\)};
 \node[tealink] at (12.3,2.35) {\(?\)};
 \draw[arr,tealink] (8.97,.82)--(11.6,.82);
 \node at (10.28,.32) {Inspect};
 \node[tealink] at (12.3,.32) {Clear};
\end{tikzpicture}
\figcap{\label{rowcount}Each column on the left starts
with one unit. Each cross removes one, and the joint
count restores the unit subtracted twice in column \(1\).
The search receives only the totals. On the right, three
pairs of individual queries leave column \(8\) as the only
possibility.}
\end{diagramfigure}

With the joint query spent, we can still ask about one
column at a time. Reading the top count first, we obtain
\((1,0)\) for column \(5\), \((0,1)\) for column \(6\)
and \((1,0)\) for column \(7\). This leaves column \(8\)
as the only possible clear column. We have found it
without ever asking about it.

\paragraph{The cost of losing the pair pattern.}
With the pairs in place, a single joint query let us
discard half the tiles. In Figure~\ref{rowcount} we
discarded half the columns at the cost of two additional
individual queries. With another joint query and two fresh
row counts, we could halve the remaining interval again.
The cost of each split has tripled, yet the number of
columns left to inspect falls at the same rate.

\begin{thm}[The cost of searching two rows]\label{general}
Let \(k\ge2\) and \(p\ge0\) be integers. Suppose each of
two rows marks at most \(k\) of the \(2k\) columns and at
least one column is marked by both rows. Let \(Q(k,p)\)
be the least number of interval queries sufficient to
find a clear column on every such table by a deterministic
search, with at most \(p\) of the queries joint. Then
\[
                 Q(k,p)=\Theta\bigl(\log k+k/2^p\bigr).
\]
The same order holds for randomized searches that succeed
with probability at least \(2/3\) on every table. Both
query limits must hold on every run.
\end{thm}

Here \(\Theta\) means that the least number of queries
lies between two positive constant multiples of the
expression in parentheses. The constants are independent
of both \(k\) and \(p\).

\begin{proof}
\emph{A search for any arrangement of the crosses.}
Start with the whole table, which we know contains a
clear column. Split the current interval as evenly as
possible, giving the right half the extra column when
the length is odd. On the left half \(I\), obtain the
two row counts \(A,B\) and the joint count \(J\). If
\(|I|-A-B+J>0\), keep the left half. Otherwise every
column on the left is occupied, so a clear column must
lie on the right. Either way, the interval we keep
still contains a clear column.

Each split costs three queries and uses one of our
\(p\) joint queries. Stop splitting when a single column
remains or when we have used all \(p\) joint queries.
Let
\[
 t=\min\{p,\lceil\log_2(2k)\rceil\},\qquad
 m=\left\lceil\frac{2k}{2^t}\right\rceil .
\]
To see why \(t\) splits leave at most \(m\) columns,
start with \(2k\le 2^t m\). When \(t=0\) we keep all
\(2k\) columns. Otherwise even the larger half after
the first split has at most \(2^{t-1}m\) columns, and
each further split reduces the exponent by one.
If we reach a single column sooner, we stop there.
By the time we have made \(t\) splits, either we have
used all \(p\) joint queries or \(2^t\ge2k\), in which
case \(m=1\).

Now inspect the remaining columns from left to right
with two individual queries apiece. If the first \(m-1\)
columns of an interval of length \(m\) all fail, its
last column must be clear. For a shorter interval we
stop even sooner. Thus we inspect at most \(m-1\)
columns, giving
\begin{equation}\label{total}
 Q(k,p)\le 3t+2(m-1)
         =3t+2\left(\left\lceil\frac{2k}{2^t}\right\rceil-1\right).
\end{equation}
The two terms count the cost of splitting and the cost
of inspecting what remains. When \(t=p\), we have
\(m-1<2k/2^p\). When \(t<p\), we have already reduced
the interval to one column, so \(m-1=0\). Since
\(t\le\log_2 k+2\le3\log_2 k\) for \(k\ge2\), we obtain
\[
             Q(k,p)\le 9\log_2 k+4\,\frac{k}{2^p}.
\]
The same search always succeeds, so it also meets the
randomized success requirement.

\emph{Why both terms are necessary.}
Suppose a search uses at most \(q\) queries in all,
at most \(p\) of them joint, and succeeds with probability
at least \(2/3\) on every table. Give it just the \(k\)
paired tables of Section~\ref{separation}, one for each
possible location of the exceptional tile. Each table
meets our two conditions, and its only clear column
identifies the exceptional tile.

Fix the random choices and count how many of these
\(k\) tables the search solves. Since it uses at most
\(q\) individual queries, Theorem~\ref{gap} bounds this
count by \((2q+1)2^p\). Here we have allowed the search
the full \(q\) individual queries even when it spends
some of its budget on joint queries.

\begin{samepage}
There is a second way to bound the same count. Imagine
drawing the search as a tree, with one branch for each
possible query result at each step. On the paired tables a joint count is
zero or one. An individual count is either the ordinary
count, one less or one more, as in Figure~\ref{endpoints}.
Thus each query gives at most three branches. After at
most \(q\) queries the resulting tree has at most \(3^q\)
leaves. At each leaf the search returns a single column,
which can be the clear column of at most one paired table.\par
\end{samepage}

Now average over the random choices. Each of the \(k\)
tables contributes its probability of success to the
average number solved. This gives a total of at least
\(2k/3\), while both upper bounds hold for every choice.
Consequently
\[
              (2q+1)2^p\ge\frac{2k}{3},
       \qquad 3^q\ge\frac{2k}{3}.
\]
Since \(k\ge2\), the second inequality forces \(q\ge1\).
Hence \(2q+1\le3q\), so that \(3q\,2^p\ge2k/3\).
Dividing this inequality by \(3\cdot2^p\) and taking
logarithms in the bound on \(3^q\) gives
\[
             q\ge\frac{2}{9}\,\frac{k}{2^p},
       \qquad q\ge\log_3(2k/3).
\]
For a direct comparison with the upper bound, observe
that \(k\le(3/2)3^q\le 2^q4^q=2^{3q}\), since \(q\ge1\).
Thus \(q\ge(\log_2 k)/3\).

Both restrictions apply to the same search. Adding them gives
\[
  2q\ge\frac13\log_2 k+\frac29\,\frac{k}{2^p}
      \ge\frac29\left(\log_2 k+\frac{k}{2^p}\right).
\]
We obtained the lower bound using only the paired tables,
and the upper bound by a search that works without the
pair pattern. Since the lower bound allows random choices
and the upper bound requires none, the optimal cost for each
family, with or without random choices, lies between
\(\tfrac19(\log_2 k+k/2^p)\) and \(9(\log_2 k+k/2^p)\).
This proves the claimed order of growth.
\end{proof}

\paragraph{A search through \(\boldsymbol{2^{20}}\) columns.}
Here \(k=2^{19}\). With the pair pattern and no joint
queries, Theorem~\ref{gap}
gives a worst-case cost of \(262{,}144\) individual
queries for an optimal deterministic search. With joint
queries alone, \(19\) suffice to locate the exceptional
tile and hence its clear column.

Without the pair pattern, allow the same number of
joint queries. After \(19\) splits only two columns
remain. Each split also used two individual queries,
and inspecting the first of the two remaining columns
takes at most two more. Thus \(19\) joint queries and
\(2\cdot19+2=40\) individual queries suffice, for a
total of \(59\).

\subsection{Sparse rows in every prefix}\label{sparseprefix}
The two rows in the lower bound each mark half the table. We can spread the
work among many rows while keeping the hard part of the search intact.

\begin{cor}\label{sparsecor}
Let \(t\ge2\) be an integer and consider \(t+2\) rows on
\(N=t^3+2t^2\) positions. Each row marks at most \(t^2\) positions in total
and at most \(\lceil n^{2/3}\rceil\) in every prefix of length \(n\).
The last two rows have a common mark. With individual queries alone,
\(\Omega(t^2)\) calls are necessary in the worst case, even with success
probability \(2/3\). Allowing joint queries on just the last two rows
gives a deterministic search with at most
\((t+3)\lceil\log_2 N\rceil\) calls.
\end{cor}
\begin{proof}
Fill the first \(t^3\) columns with one mark each, cycling through the
first \(t\) rows. Leave those rows empty in the final \(2t^2\) columns.
There draw the paired example with \(t^2\) tiles in the last two rows,
which are empty in the first part. Each early row uses at most
\(\lceil n/t\rceil\le\lceil n^{2/3}\rceil\) marks for \(n\le t^3\).
After that point even the full allowance \(t^2\) respects the prefix bound.

An individual count in the early rows is known without learning the hidden
tile. In either of the final rows we can answer by restricting the interval
to the suffix. The unique clear position is there. The lower bound therefore
follows from Corollary~\ref{random} with \(k=t^2\) and \(p=0\).
Figure~\ref{suffix} shows the construction for \(t=3\).

\begin{diagramfigure}
\centering
\begin{tikzpicture}[x=.273cm,y=.36cm]
\fill[muted!6] (0,2) rectangle (27,5);
\fill[tealink!9] (27,0) rectangle (45,2);
\fill[tealink!29] (38,0) rectangle (39,5);
\foreach \x in {1,...,44} \draw[black!20,very thin] (\x,0)--(\x,5);
\foreach \y in {1,...,4} \draw[black!28,very thin] (0,\y)--(45,\y);
\draw[muted] (0,0) rectangle (45,5);
\draw[tealink,thick] (27,0)--(27,5);
\foreach \i in {0,...,26}{
 \pgfmathtruncatemacro{\row}{mod(\i,3)}
 \fill[warm] (\i+.5,4.5-\row) circle (2.25pt);}
\foreach \i in {0,...,8}{
 \fill[warm] (27.5+2*\i,1.5) circle (2.25pt);
 \ifnum\i=5 \fill[warm] (27.5+2*\i,.5) circle (2.25pt);
 \else \fill[warm] (28.5+2*\i,.5) circle (2.25pt);\fi}
\foreach \i in {1,...,5} \node[left] at (0,5.5-\i) {\(\i\)};
\node at (13.5,5.83) {\(27\) fixed columns};
\node at (36,5.83) {\(9\) possible tiles};
\draw[arr] (38.5,-1.02)--(38.5,-.04);
\end{tikzpicture}
\figcap{\label{suffix}Each dot is a rejection. Each of the five rows has
nine marks. The first three rows cover the first \(27\) positions, whatever
happens in the last two. Here the double mark at \(38\) leaves \(39\) clear.}
\end{diagramfigure}

For any table with the stated promises the total number of marks is at most
\(N\). Subtracting the last two rows' coincidences gives mass at most
\(N-1\). This mass counts every occupied position at least once and is
additive on disjoint intervals. As in Theorem~\ref{search}, bisect and keep
a half whose mass is smaller than its length. Each step takes \(t+2\)
individual queries and one joint query.
\end{proof}
Here the number of rows grows with the length of the list. For a fixed
number \(m\) of rows the same prefix bound would guarantee a clear column
as soon as \(m\lceil n^{2/3}\rceil<n\). That cutoff depends only on \(m\).

\section{Returning to the prime search}\label{application}
In the problem that led us to the staircase, each column
stood for a prime \(p\) and each row for a Dirichlet
\(L\)-function. We marked a cross whenever
the quadratic twist by \(p\) had a zero in the prescribed band.
We wanted a single prime whose column was clear from
top to bottom~\citep{one}.

Suppose we want such a prime beyond a given cutoff \(b\).
In Section~\ref{window} we measured the size of a search
window by counting the candidates in it. The estimate for
a row of our prime table, however, tells us how many primes
it can reject up to a given value of \(X\). As we move
\(X\) to the right, new primes enter the window \((b,X]\),
but the rows are also allowed more crosses. How do we know
that at some point there will be more primes in the window
than the rows can cover?

\begin{prop}[An effective search window for primes]\label{primewindow}
Let the candidates be the primes \(p\equiv a\pmod M\),
where \(M\ge1\) and \(\gcd(a,M)=1\). Suppose that for
every integer \(X\ge X_0\), test \(i\) rejects at most
\(C_i X^{1-\delta}\) candidates up to \(X\), for
\(i=1,\ldots,m\). Assume that the threshold \(X_0\),
the nonnegative rational numbers \(C_i\) and the rational
number \(0<\delta<1\) are known.

Let \(C=\sum_{i=1}^m C_i\) and let \(P(b,X)\) count the
candidates in \((b,X]\). For any integer \(b\ge0\), start
at any integer \(X\ge X_0\) with \(X>b\). At each step,
stop if
\begin{equation}\label{stop}
                     P(b,X)>C X^{1-\delta}.
\end{equation}
Otherwise double \(X\) and repeat. This procedure terminates,
and at the stopping point any
\(\lfloor C X^{1-\delta}\rfloor+1\) distinct candidates
in \((b,X]\) include a prime that passes every test.
\end{prop}

\begin{proof}
\emph{What we know when the search stops.}
Adding the row bounds gives at most \(C X^{1-\delta}\)
crosses, even if we include those at primes up to \(b\).
Since every rejected prime accounts for at least one cross,
at most \(\lfloor C X^{1-\delta}\rfloor\) primes in our
window can be rejected. By~\eqref{stop} we have enough
primes to choose a list one longer than this. Whichever
primes we choose, at least one column must be clear.

\emph{Why the search must stop.}
Suppose that the comparison fails every time. As we move
the right endpoint from \(Y\) to \(2Y\), consider just the
primes we add to the list of candidates. Give each of them
a column of width one and height \(1/p\), arranging the
columns in order of increasing \(p\). The area of the
staircase we build in this way is the sum of the reciprocals
of the primes we encounter.

\begin{diagramfigure}
\centering
\begin{tikzpicture}[x=1.35cm,y=1cm]
\foreach \start/\stop/\Y/\top in {0/2/10/20,2/4/20/40,4/8/40/80}{
  \pgfmathsetmacro{\htop}{28/\Y}
  \fill[warm!8] (\start,0) rectangle (\stop,\htop);
  \draw[warm,densely dashed,thick] (\start,0)--(\start,\htop)
     --(\stop,\htop)--(\stop,0);
  \node[above,text=warm,inner sep=2pt] at ({(\start+\stop)/2},\htop)
     {\(1/\Y\)};
  \draw[muted] (\start+.035,-.55)--++(0,-.09)
    --(\stop-.035,-.64)--++(0,.09);
  \node[below] at ({(\start+\stop)/2},-.67) {\((\Y,\top]\)};
}
\foreach \x/\p in {0/13,1/17,2/29,3/37,4/41,5/53,6/61,7/73}{
  \filldraw[fill=tealink!22,draw=tealink] (\x,0) rectangle (\x+1,{28/\p});
  \node[below] at (\x+.5,0) {\(\p\)};
}
\node[left] at (-.06,-.28) {\(p\)};
\end{tikzpicture}
\figcap{\label{primeblocks}The primes congruent to \(1\) modulo
\(4\) between \(10\) and \(80\). The first two columns have
area \(1/13+1/17\). Raising both to the dashed edge gives a
rectangle of area \(2/10\). Each time we double the endpoint,
the height of the next rectangle halves.}
\end{diagramfigure}

The last two rectangles in Figure~\ref{primeblocks} have
the same area. The rectangle over \((40,80]\) is half as high
as the one over \((20,40]\), but twice as wide. To see how
much area we can add
at each doubling, we must therefore keep track of the width
as well as the height.

In the interval \((Y,2Y]\) every column has height less
than \(1/Y\). The width is \(P(Y,2Y)\), which is at most
\(P(b,2Y)\) since the latter count includes all the earlier
columns. By our assumption, the comparison~\eqref{stop}
failed at \(2Y\). Summing over candidate primes gives
\[
 \sum_{\substack{Y<p\le 2Y\\ p\equiv a\pmod M}}\frac1p
 \ \le\ \frac{P(b,2Y)}{Y}
 \ \le\ \frac{C(2Y)^{1-\delta}}{Y}
 \ =\ C\,2^{1-\delta}Y^{-\delta}.
\]
Each time we double \(Y\), the bound on the right is
multiplied by \(2^{-\delta}<1\). Adding these bounds gives
a convergent geometric series, so the entire staircase
would have finite area.

But Equations~(1.2) and~(1.3) of~\citep{meng} show that
the sum of \(1/p\) over all primes in our residue class diverges.
Omitting the finitely many primes up to our starting point
cannot change this. Thus~\eqref{stop} must hold after finitely many steps.
\end{proof}

\paragraph{Carrying out the comparison.}
Write \(C=A/D\) and \(1-\delta=r/s\) with nonnegative
integers \(A,r\) and positive integers \(D,s\). We can
count the candidate primes by testing successive integers
for primality and membership in the residue class. To
check~\eqref{stop} we need only compare integers, since
\[
 P(b,X)>C X^{1-\delta}
 \quad\Longleftrightarrow\quad
 \bigl(D\,P(b,X)\bigr)^s>A^s X^r.
\]
The smallest nonnegative integer that passes this comparison
in place of \(P(b,X)\) is the length of the list in
Proposition~\ref{primewindow}. If the original estimates use
irrational constants \(C_i\), we may use any known rational
upper bounds for them.

\paragraph{Which prime passes every test?}
In the application to quadratic twists, a density estimate
with unspecified constants can guarantee a suitable prime
beyond every \(b\) without telling us when to stop doubling.
Once we know the constants and the threshold, we can write
down a finite list containing such a prime without examining
a single twisted \(L\)-function.

Take, for instance, the first \(\lfloor C X^{1-\delta}\rfloor+1\)
candidate primes beyond \(b\). Their columns contain fewer
crosses than there are columns, so we can use the search
of Section~\ref{find} with individual row counts alone.
If the left half contains fewer crosses than columns, we
keep it. Otherwise the right half must have this property.
Repeating the argument leaves a single column with no cross.

The difficulty in applying this search to quadratic twists
appears as soon as we ask for the first count. For how
many primes in the left half does the twist of the first
\(L\)-function have a zero in the band? The density estimate
bounds the number of such primes up to \(X\). It supplies
neither the count in this interval nor a test for an
individual prime.

\clearpage

\paragraph{Verification.}
We used Lean to verify the criterion for a universal list,
the construction of a shortest one when it exists, and the
query bounds for deterministic and randomized search.
For Theorem~\ref{search} the formal proof follows both stages
from the interval counts to a clear column. It also covers
the sparse tables of Corollary~\ref{sparsecor}.
For Proposition~\ref{primewindow}, the Lean proof of termination
uses the divergence of \(\sum_p(\log p)/p\) in place of
\(\sum_p 1/p\).
The Lean proofs and build instructions are available on
Zenodo~\citep{li2026sparselean}.

For Proposition~\ref{weak} we verified the certificate test,
bounds on the lengths of the numbers it uses and the reduction
from \textsc{Subset Sum}. We also checked operation counts
for the verifier and both dynamic programs under a model
that charges for arithmetic, comparisons and table access.
The passage from these bounds to weak \mbox{NP-completeness}
uses the usual binary encoding and the cited complexity result
for \textsc{Subset Sum}. We tested the Python programs separately.

\paragraph{Acknowledgements.}
Astra 6.3 assisted with the mathematical arguments,
formalization, computational checks, literature search, and drafting of prose.

\bibliographystyle{plainnat}
\bibliography{Sparse-Search}

@article{hunter,
 author={Hunter, David}, title={An Upper Bound for the Probability of a Union},
 journal={Journal of Applied Probability}, volume={13}, number={3},
 pages={597--603}, year={1976}, doi={10.2307/3212481}
}

@misc{li2026sparselean,
 author={Li, Edward},
 title={{Lean 4 Formalization of Sparse Hitting Sets and Interval Search for Overlapping Tests}},
 howpublished={Zenodo, version 1.0.0},
 year={2026}, note={\doi{10.5281/zenodo.25678761}}
}

@misc{one,
 author={Li, Edward}, title={{One Prime for All Characters. A Staircase Proof for Quadratic Twists}},
 howpublished={ResearchGate preprint}, year={2026}, note={\doi{10.13140/RG.2.2.22463.34723}}
}

@misc{meng,
 author={Meng, Xianchang},
 title={{Large bias for integers with prime factors in arithmetic progressions}},
 howpublished={\href{https://arxiv.org/abs/1607.01882v5}{arXiv:1607.01882v5}}, year={2017},
 archivePrefix={arXiv}, eprint={1607.01882v5},
 note={\doi{10.48550/arXiv.1607.01882}}
}

@article{raghavan,
 author={Raghavan, Prabhakar}, title={{Probabilistic Construction of Deterministic Algorithms: Approximating Packing Integer Programs}},
 journal={Journal of Computer and System Sciences}, volume={37}, number={2},
 pages={130--143}, year={1988}, doi={10.1016/0022-0000(88)90003-7}
}

@misc{spark,
 author={Alexeev, Boris and Cahill, Jameson and Mixon, Dustin G.},
 title={{Full Spark Frames}},
 howpublished={\href{https://arxiv.org/abs/1110.3548v2}{arXiv:1110.3548v2}}, year={2012},
 archivePrefix={arXiv}, eprint={1110.3548v2},
 note={\doi{10.48550/arXiv.1110.3548}}
}

@misc{minpack,
 author={Bentz, C{\'e}dric and {Le Bodic}, Pierre},
 title={{A note on \textquotedblleft Approximation schemes for a subclass of subset selection problems\textquotedblright, and a faster FPTAS for the Minimum Knapsack Problem}},
 howpublished={arXiv preprint 1607.07950}, year={2016}, note={\doi{10.48550/arXiv.1607.07950}}
}

@misc{bringmann,
 author={Bringmann, Karl},
 title={{A Near-Linear Pseudopolynomial Time Algorithm for Subset Sum}},
 howpublished={\href{https://arxiv.org/abs/1610.04712v2}{arXiv:1610.04712v2}}, year={2017},
 archivePrefix={arXiv}, eprint={1610.04712v2},
 note={\doi{10.48550/arXiv.1610.04712}}
}

@article{interval05,
 author={Cicalese, Ferdinando and Damaschke, Peter and Vaccaro, Ugo},
 title={Optimal group testing algorithms with interval queries and their application to splice site detection},
 journal={International Journal of Bioinformatics Research and Applications},
 year={2005}, volume={1}, number={4}, pages={363--388}, doi={10.1504/IJBRA.2005.008441}
}

@article{interval07,
 author={Cicalese, Ferdinando and Damaschke, Peter and Tansini, Libertad and Werth, S{\"o}ren},
 title={Overlaps help: Improved bounds for group testing with interval queries},
 journal={Discrete Applied Mathematics}, year={2007}, volume={155}, number={3},
 pages={288--299}, doi={10.1016/j.dam.2006.07.002}
}

@article{boros,
 author={Boros, Endre and Scozzari, Andrea and Tardella, Fabio and Veneziani, Pierangela},
 title={Polynomially computable bounds for the probability of the union of events},
 journal={Mathematics of Operations Research}, volume={39}, number={4}, pages={1311--1329},
 year={2014}, doi={10.1287/moor.2014.0657}
}

@inproceedings{dagan,
 author={Dagan, Yuval and Filmus, Yuval and Gabizon, Ariel and Moran, Shay},
 title={Twenty (simple) questions},
 booktitle={Proceedings of the 49th Annual {ACM SIGACT} Symposium on Theory of Computing},
 pages={9--21}, year={2017}, publisher={ACM}, doi={10.1145/3055399.3055422}
}

@misc{sernau2026compact,
 author={Sernau, Luke},
 title={{GRH for Dirichlet $L$-functions, in Lean 4}},
 howpublished={Compact edition, \texttt{grh-compact}},
 year={2026}, note={\url{https://github.com/lsernau/grh-lean}}
}

@article{hopcroftkarp,
 author={Hopcroft, John E. and Karp, Richard M.},
 title={{An $n^{5/2}$ Algorithm for Maximum Matchings in Bipartite Graphs}},
 journal={SIAM Journal on Computing}, volume={2}, number={4},
 pages={225--231}, year={1973}, doi={10.1137/0202019}
}
\end{document}